%% file: main.tex
\documentclass{jfm}
\usepackage{natbib}

\input{shorthands.tex}

\usepackage{mathtools}
\usepackage{newtxtext}
\usepackage{newtxmath}
\usepackage{mleftright}
\mleftright

\usepackage{graphicx}
\usepackage{etoolbox}
\usepackage{subcaption}
\usepackage{booktabs}

\usepackage{enumitem}
\usepackage{setspace}
\usepackage{color,soul}
\hypersetup{colorlinks=true, urlcolor=blue, citecolor=black, linkcolor=black}

\newcommand{\vm}[1]{\boldsymbol{#1}}
\renewcommand{\Reynolds}{\Rey}
\newcommand{\PPMl}{PPM-L}
\newcommand{\PPMh}{PPM-H}
\newcommand{\PPMvm}{PPM-VM}
\newcommand{\Jm}{\si{\joule\per\cubic\meter}}

\makeatletter
\@ifundefined{paragraph}{%
  \newcommand{\paragraph}[1]{\par\smallskip\noindent\textbf{#1}\hspace{0.75em}\ignorespaces}}{}
\makeatother

\makeatletter
\def\absfooterflag{}
\def\pagelimitfooter{}
\def\ps@titlepage{\leftskip\z@\let\@mkboth\@gobbletwo\vfuzz=5\p@
  \def\@oddhead{\@j@urnal \hfil\llap{\thepage}}%
  \def\@evenhead{\@j@urnal \hfil\llap{\thepage}}%
  \def\@oddfoot{}%
  \def\@evenfoot{}%
  \def\sectionmark##1{}%
  \def\subsectionmark##1{}%
}
\patchcmd{\@maketitle}{(Received xx; revised xx; accepted xx)}{}{}{}
\makeatother

\title{Acoustic focusing of millimetre-scale particles at finite Reynolds number}

\author{Justin Lamouche\aff{1},
 Lucka Barbeau\aff{2}
 \and Bruno Blais\aff{1}
  \corresp{\email{bruno.blais@polymtl.ca}}}

\affiliation{\aff{1}CHAOS laboratory, Department of Chemical Engineering, Polytechnique Montréal, Montréal, QC H3T 1J4, Canada
 \aff{2}National Research Council Canada, Boucherville, QC, Canada}

\begin{document}

\maketitle

\begin{abstract}
\input{0-abstract}
\end{abstract}

\section{Introduction}
\input{1-introduction}

\section{Problem formulation}
\input{2-formulation}

\section{Numerical method}
\input{3-numerical-method}

\section{Verification against particle-resolved simulation}
\input{4-validation}

\section{Results and discussion}
\input{5-results}

\section{Conclusions}
\input{6-conclusions}

\clearpage
\appendix
\input{annexes}

\backsection[Acknowledgements]{This research was enabled in part by support provided by Calcul Québec and the Digital Research Alliance of Canada.}

\backsection[Funding]{This work was supported successively through scholarships by the Natural Sciences and Engineering Research Council of Canada (NSERC) and the Fonds de recherche du Québec (FRQ, grant number 2009839).}

\backsection[Declaration of interests]{The authors report no conflict of interest.}

\backsection[Declaration of generative AI use]{The authors used Claude (Anthropic), a large language model, to assist with the development, review and verification of the code of the point-particle model and of the analysis scripts. The authors reviewed and edited all AI-generated content and take full responsibility for the content of the publication.}

\backsection[Data availability statement]{The point-particle model, the input files of the particle-resolved simulations and the particle trajectories that support the findings of this study are openly available on Zenodo~\citep{lamoucheDataAcousticFocusing2026}. Lethe is open source and available at \url{https://github.com/chaos-polymtl/lethe}.}

\bibliographystyle{jfm}
\bibliography{reference}

\end{document}

%% file: shorthands.tex
\usepackage{amssymb}
\usepackage{amsmath}
\usepackage{bm}
\usepackage{amsfonts}
\usepackage[hidelinks]{hyperref}

\usepackage{xcolor}
\usepackage{siunitx}

\newcommand{\norm}[2][]{{\left\| #2 \right\|}_{#1}}

\newcommand{\Reynolds}{\mathrm{Re}}

%% file: 0-abstract.tex
Acoustic focusing of microplastics involves particles of $\SI{100}{\micro\meter}$ to $\SI{5}{\milli\meter}$. At these sizes the particle Reynolds number reaches $2 \times 10^4$, and inertia, virtual mass, the history force and a drag beyond the Stokes regime act on the particle as it approaches the pressure node of a standing wave. This challenging problem is studied with three descriptions: particle-resolved direct numerical simulations as the reference, a point-particle model, and a mass-spring-damper analogy of its linearised dynamics. Focusing falls into two regimes on either side of critical damping, the lowest acoustic energy density at which the particle overshoots the node. Below it the particle migrates monotonically towards the node, and above it the focusing time is set by the decay of its oscillation.  The drag on a millimetre-scale particle grows faster than linearly with its velocity, so a faster oscillation is damped faster and the focusing time keeps decreasing. Doubling the acoustic energy density shortens it by \SI{23}{\percent} to \SI{28}{\percent}, against \SI{50}{\percent} in the migration regime. At $\SI{2.5}{\milli\meter}$ the point-particle model follows the focusing time of the simulations over four orders of magnitude of acoustic energy density. Near critical damping, its damping is within \SI{5}{\percent} of theirs up to $\SI{1}{\milli\meter}$ and \SI{46}{\percent} lower at $\SI{5}{\milli\meter}$. The analogy gives the acoustic energy density of critical damping in closed form and estimates the focusing time without calibration parameters.

%% file: 1-introduction.tex
Acoustophoresis, the manipulation of particles dispersed in a fluid using acoustic radiation forces, is a well-established separation and focusing technology in microfluidic systems~\citep{laurellChipIntegratedStrategies2007}. Particles smaller than $\SI{100}{\micro\meter}$ are moved towards the pressure nodes of a standing acoustic wave by the acoustic radiation force (ARF). At these scales the hydrodynamic force on them is the Stokes drag. Inertia is negligible, and the particle response to the acoustic field is monotonic. This underpins the design of existing acoustic particle control strategies~\citep{peterssonFreeFlowAcoustophoresis2007, bruusAcoustofluidics10Scaling2012}.

These strategies establish a standing wave across a microchannel whose width is tuned to a half-wavelength, the bulk acoustic wave configuration, or generate surface acoustic waves with interdigitated transducers~\citep{laurellChipIntegratedStrategies2007, friendMicroscaleAcoustofluidicsMicrofluidics2011b, lenshofAcoustofluidics8Applications2012a}. Separation exploits the dependence of the radiation force on particle size and acoustic contrast, so that larger and higher-contrast particles migrate fastest~\citep{peterssonFreeFlowAcoustophoresis2007}. The sign of the acoustic contrast factor further partitions populations: most solid particles focus at the pressure nodes, whereas bubbles and lipid droplets collect at the antinodes~\citep{bruusAcoustofluidics7Acoustic2012}.

Extending acoustophoresis to microplastics requires operating at larger length scales, with particle diameters from \SI{100}{\micro\meter} up to \SI{5}{\milli\meter}{}, the upper size by which microplastics are commonly defined~\citep{hidalgo-ruzMicroplasticsMarineEnvironment2012}. The application motivating the present work is to focus them into a controlled stream so that they can be imaged and characterised by independent means. The particle Reynolds number then reaches $20$ for the smallest particles and $2 \times 10^4$ for the largest, outside the Stokes regime. The inertia of the particle and of its virtual mass is no longer negligible, and the history force introduces a phase lag through the memory of the flow around the particle~\citep{maxeyEquationMotionSmall1983, meiFlowDueOscillating1994}, as measured for a levitated bead~\citep{morrellAcoustodynamicMassDetermination2023a}. The drag must also be modelled beyond the linear Stokes regime~\citep{cliftBubblesDropsParticles2013}. Existing predictive models for acoustic particle control retain the Stokes simplification~\citep{barnkobMeasuringLocalPressure2010, mullerNumericalStudyMicroparticle2012a}, leaving a gap between the physics governing millimetre-scale particles and the design tools available for them.

This work asks how a millimetre-scale particle approaches the pressure node of a standing wave once these effects are present, and how the answer depends on particle diameter and acoustic energy density. The particle is carried by the fully developed laminar flow of a straight duct of square cross-section, between thickness-mode piezoelectric transducers mounted on two opposing walls. Three descriptions are combined. Particle-resolved direct numerical simulations (PR-DNS), performed with the open-source software Lethe~\citep{alphoniusLethe10OpenSource2025, blaisLetheOpensourceParallel2020} and its sharp-interface immersed boundary method~\citep{barbeauHighorderMovingImmersed2024, barbeauDevelopmentHighorderContinuous2022}, resolve the particle hydrodynamics without force models and serve as the reference. A point-particle model (PPM) of the Maxey--Riley--Gatignol type~\citep{maxeyEquationMotionSmall1983}, with the radiation force from the Gor'kov potential, Clift--Gauvin drag, virtual mass, the history force and the Saffman and Magnus lift forces, is verified against them. It is then swept, without the lift forces, over particle diameter and acoustic energy density, for a small fraction of the cost of the PR-DNS. A mass-spring-damper analogy of its linearised dynamics, finally, gives the acoustic energy density of critical damping in closed form and estimates the focusing time.

Focusing falls into two regimes, joined near critical damping, which is the lowest acoustic energy density at which the particle overshoots the node on its approach. Below it the particle migrates to the node under drag, and above it the focusing time is set by the decay of the residual oscillation. In the linearised dynamics, every particle of a given material reaches critical damping at the same Womersley number, so particle diameter only changes the acoustic energy density at which that point lies. With the Stokes drag the focusing time would level off as the acoustic energy density increases. The drag on a millimetre-scale particle grows faster than linearly with its velocity, so the focusing time keeps decreasing, with diminishing returns. Of the forces added to the drag and the radiation force, the history force matters most for reproducing the PR-DNS. At critical damping it provides \SI{72}{\percent} of the inertia and \SI{36}{\percent} of the damping of the analogy, and without it the PPM oscillates with a shorter period than the PR-DNS. Gravity along the acoustic axis imposes a minimum acoustic energy density that does not depend on particle diameter.

%% file: 2-formulation.tex
\label{sec:setup}

\begin{figure}
  \centering
  \includegraphics[width=0.9\linewidth]{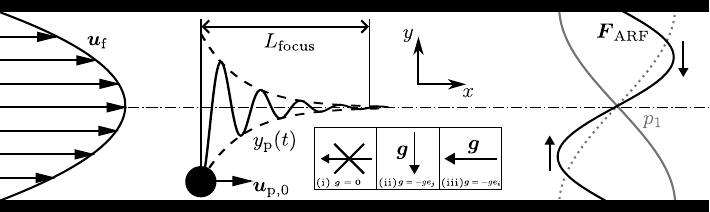}
  \caption{Schematic of the problem, in the plane of the acoustic axis. A particle released off-axis at velocity $\vm{u}_{\mathrm{p},0}$ in the fully developed duct flow $\vm{u}_\mathrm{f}$ is driven by the standing acoustic field $p_1$ towards the pressure node at the duct centre, along the transverse trajectory $y_\mathrm{p}(t)$. The time it takes is the focusing time $t_\mathrm{focus}$. On the right, the radiation force $\boldsymbol{F}_\mathrm{ARF}$ changes sign across the node. The inset boxes show the three gravity cases (i)--(iii) of \S\,\ref{sec:gravity_cases}.}
  \label{fig:rom_schematic}
\end{figure}

The system considered is a single particle in a Newtonian fluid confined in a straight duct of square cross-section of side $H$ (figure~\ref{fig:rom_schematic}). The coordinate $x$ is along the flow and $y$ along the acoustic axis, with unit vectors $\vm{e}_i$ and $\vm{e}_j$. The background flow is the steady, fully developed laminar flow in the duct, given by the classical Fourier-series solution~\citep{whiteViscousFluidFlow2006} truncated at $128$ odd modes. Its bulk Reynolds number is $\Reynolds = \rho_\mathrm{f} U_\mathrm{b} H / \mu \approx 100$, where $\rho_\mathrm{f}$ is the fluid density, $U_\mathrm{b}$ the bulk velocity, $\mu$ the dynamic viscosity and $\nu_\mathrm{f} = \mu/\rho_\mathrm{f}$ the kinematic viscosity. The acoustic field is generated by two ultrasonic transducers lining opposite walls and taken as infinitely long. It is modelled as an ideal one-dimensional standing wave with a pressure node at the duct centre, $y = 0$, parameterised by the acoustic energy density $E_\mathrm{ac}$~\citep{bruusAcoustofluidics10Scaling2012}.

Particle diameters range from $d_\mathrm{p} = \SI{100}{\micro\meter}$ to $\SI{5}{\milli\meter}$. The particle Reynolds number is $\Reynolds_\mathrm{p} = \rho_\mathrm{f} \norm{\vm{u}_\mathrm{f} - \vm{u}_\mathrm{p}} d_\mathrm{p} / \mu$. At the velocity for which the drag balances the maximum radiation force, it ranges from $5 \times 10^{-4}$ for the smallest particles at the lowest acoustic energy density to $2 \times 10^4$ for the largest at the highest. The Stokes regime, $\Reynolds_\mathrm{p} < 1$~\citep{balachandarTurbulentDispersedMultiphase2010}, therefore covers only part of the range considered.

\label{sec:gravity_cases}In every case the particle is released at $y_0 = -\lambda/8$, one eighth of an acoustic wavelength from the pressure node, which is the position of maximum acoustic radiation force. It is released with the carrier flow, at the local fluid velocity, $\vm{u}_{\mathrm{p},0} = \vm{u}_\mathrm{f}(\vm{x}_0)$, and turning at half the local vorticity~\citep{happelLowReynoldsNumber1983}, as a particle already carried by the flow enters the acoustic field. Weight and buoyancy enter as one net body force (\S\,\ref{sec:buoy}), and three orientations of it are studied:
\begin{enumerate}
  \item[(i) ] No gravity, $\vm{g} = \vm{0}$. This case isolates the acoustic dynamics.
  \item[(ii) ] Gravity along the acoustic axis, $\vm{g} = -g\,\vm{e}_j$. The net force acts along the acoustic axis and competes with the acoustic radiation force directly, so the particle can only come to rest off the node, where the radiation force balances its net weight (\S\,\ref{sec:results_gravity}).
  \item[(iii) ] Gravity along the flow direction, $\vm{g} = -g\,\vm{e}_i$. The net force is orthogonal to the acoustic radiation force and gives the particle a streamwise slip against the carrier flow (\S\,\ref{sec:results_gravity}).
\end{enumerate}

The material and operating properties, polystyrene in water throughout, are collected in table~\ref{tab:properties}.

\begin{table}
  \centering
  \begin{tabular}{llll}
    \textbf{Quantity} & \textbf{Symbol} & \textbf{Value} & \textbf{Units} \\[3pt]
    \multicolumn{4}{l}{Fluid (water, \SI{20}{\celsius})} \\
    \hline 
    Density                 & $\rho_\mathrm{f}$ & $1000$    & \si{\kilogram\per\cubic\meter} \\
    Dynamic viscosity       & $\mu$             & $1.0\times10^{-3}$ & \si{\pascal\second} \\
    Speed of sound          & $c_\mathrm{f}$    & $1500$    & \si{\meter\per\second} \\[6pt]
    \multicolumn{4}{l}{Duct and flow} \\
    \hline 
    Duct side               & $H$               & $25$      & \si{\milli\meter} \\
    Bulk (mean) velocity    & $U_\mathrm{b}$    & $4.0$     & \si{\milli\meter\per\second} \\
    Bulk Reynolds number    & $\Reynolds$       & $100$     & --- \\[6pt]
    \multicolumn{4}{l}{Acoustic field} \\
    \hline 
    Frequency               & $f$               & $30$      & \si{\kilo\hertz} \\
    Wavelength              & $\lambda = c_\mathrm{f}/f$ & $50$ & \si{\milli\meter} \\
    Release position        & $y_0 = -\lambda/8$ & $-6.25$  & \si{\milli\meter} \\
    Acoustic energy density & $E_\mathrm{ac}$   & $10^{-1}$ to $10^{4}$ & \Jm \\[6pt]
    \multicolumn{4}{l}{Particle} \\
    \hline 
    Diameter range        & $d_\mathrm{p}$    & $0.1$ to $5$ & \si{\milli\meter} \\
    Material                & ---               & polystyrene & --- \\
    Density                 & $\rho_\mathrm{p}$ & $1050$    & \si{\kilogram\per\cubic\meter} \\
    Speed of sound          & $c_\mathrm{p}$    & $2350$    & \si{\meter\per\second} \\
    Density ratio           & $\rho_\mathrm{p}/\rho_\mathrm{f}$ & $1.05$ & --- \\
    Acoustic contrast factor & $\Phi$          & $0.220$   & --- \\
  \end{tabular}
  \caption{Physical properties and operating conditions. The contrast factor $\Phi$ is computed from \eqref{eq:contrast} with the fluid properties of the first block. It is positive, so the particle focuses at the pressure node.}
  \label{tab:properties}
\end{table}

The analysis assumes a positive acoustic contrast factor $\Phi$ \eqref{eq:contrast}, so that the node is a stable equilibrium. It also assumes, as the point-particle description requires, a particle small compared with the acoustic wavelength and the duct width. At $\SI{30}{\kilo\hertz}$ in water the largest particle spans \SI{10}{\percent} of the $\SI{50}{\milli\meter}$ wavelength and \SI{20}{\percent} of the duct width. The correction of the radiation force for the finite size of the particle~\citep{kingAcousticRadiationPressure1934, hasegawaAcousticRadiationPressure1969, pazosospinaParticleSizeEffect2022} remains under \SI{10}{\percent} at $\SI{5}{\milli\meter}$, and the effect of the duct width is assessed in \S\,\ref{sec:leaves_out}. Acoustic streaming is not modelled. The ratio of the velocity it induces to that induced by the radiation force varies as $(d_\mathrm{c}/d_\mathrm{p})^2$, with a critical diameter $d_\mathrm{c} = \SI{11}{\micro\meter}$ at $\SI{30}{\kilo\hertz}$~\citep{barnkobAcousticRadiationStreaming2012}, and is below \SI{1.2}{\percent} for the particles of this study.

\subsection{Point-particle model}
\label{sec:rom}

The translational equation of motion for a single rigid spherical particle of diameter $d_\mathrm{p}$, density $\rho_\mathrm{p}$ and mass $m_\mathrm{p} = \pi d_\mathrm{p}^3 \rho_\mathrm{p}/6$ reads
\begin{equation}
  m_\mathrm{p} \, \dot{\vm{u}}_\mathrm{p}
  = \vm{F}_\text{ARF}
  + \vm{F}_\text{drag}
  + \vm{F}_\text{VM}
  + \vm{F}_\text{Basset}
  + \vm{F}_\text{buoy}
  + \vm{F}_\text{Saff}
  + \vm{F}_\text{Magnus},
  \label{eq:eom}
\end{equation}
where $\vm{u}_\mathrm{p}$ is the particle velocity and $\dot{\vm{u}}_\mathrm{p}$ its time derivative. This decomposition follows the Maxey--Riley--Gatignol framework for the motion of a small rigid sphere in a non-uniform unsteady flow \citep{maxeyEquationMotionSmall1983, gatignolFAXENFORMULAERIGID1983a}, augmented with the acoustic radiation force. The Faxén corrections for the curvature of the background flow across the particle are omitted. They scale as $(d_\mathrm{p}/H)^2$ and reach \SI{2.3}{\percent} of the flow velocity at the duct centre at $\SI{5}{\milli\meter}$.

\subsubsection{Acoustic radiation force}
\label{sec:arf}

For the ideal standing wave of \S\,\ref{sec:setup}, the incident first-order acoustic pressure field $p_1$ and velocity field $\vm{v}_1 = v_1\,\vm{e}_j$ are
\begin{equation}
  p_1(y,t) = p_0 \sin(ky)\cos(\omega t),
  \qquad
  v_1(y,t) = \frac{p_0}{\rho_\mathrm{f} c_\mathrm{f}} \cos(ky)\sin(\omega t),
  \label{eq:standing_wave}
\end{equation}
where $k = \omega / c_\mathrm{f}$ is the acoustic wavenumber, $\omega = 2\pi f$ the angular driving frequency, $c_\mathrm{f}$ the speed of sound in the fluid, and $p_0$ the pressure amplitude. The time-averaged acoustic energy density ($E_\mathrm{ac}$) is
\begin{equation}
  E_\mathrm{ac} = \frac{p_0^2}{4\rho_\mathrm{f} c_\mathrm{f}^2},
  \label{eq:eac}
\end{equation}
which is the single control parameter used throughout this study.

The time-averaged acoustic radiation force on a compressible sphere of radius $R_\mathrm{p} = d_\mathrm{p}/2$, for $kR_\mathrm{p} \ll 1$, derives from the Gor'kov potential~\citep{gorkovForcesActingSmall1962}, written with the monopole and dipole scattering coefficients $f_1$ and $f_2$ as in \citet{bruusAcoustofluidics7Acoustic2012},
\begin{equation}
  U_\text{Gor'kov} = 2\pi R_\mathrm{p}^3
  \left[
    \frac{f_1}{3\rho_\mathrm{f} c_\mathrm{f}^2}\langle p_1^2 \rangle
    - \frac{\rho_\mathrm{f} f_2}{2}\langle \norm{\vm{v}_1}^2 \rangle
  \right],
  \label{eq:gorkov}
\end{equation}
where $\langle\cdot\rangle$ is the time average over an acoustic period and $p_1$ and $\vm{v}_1$ are the fields~\eqref{eq:standing_wave} at the particle position. The scattering coefficients are
\begin{equation}
  f_1 = 1 - \frac{\rho_\mathrm{f} c_\mathrm{f}^2}{\rho_\mathrm{p} c_\mathrm{p}^2}, \qquad
  f_2 = \frac{2(\rho_\mathrm{p} - \rho_\mathrm{f})}{2\rho_\mathrm{p} + \rho_\mathrm{f}}.
  \label{eq:f1f2}
\end{equation}
Substituting the time-averaged fields $\langle p_1^2 \rangle = \tfrac{1}{2}p_0^2\sin^2(ky)$ and $\langle \norm{\vm{v}_1}^2 \rangle = \tfrac{1}{2}(p_0/\rho_\mathrm{f} c_\mathrm{f})^2\cos^2(ky)$ from \eqref{eq:standing_wave} into \eqref{eq:gorkov} and taking $\vm{F}_\text{ARF} = -\vm{\nabla} U_\text{Gor'kov}$ gives a force that is transverse,
\begin{equation}
  F_{\text{ARF},y} = -3 V_\mathrm{p} \, k \, E_\mathrm{ac} \, \Phi \, \sin(2ky),
  \label{eq:farf}
\end{equation}
where $V_\mathrm{p} = \pi d_\mathrm{p}^3/6$ is the particle volume and
\begin{equation}
  \Phi = \frac{f_1}{3} + \frac{f_2}{2}
  \label{eq:contrast}
\end{equation}
is the acoustic contrast factor. For $\Phi > 0$, as for polystyrene in water, the force moves the particle towards the pressure node at the duct centre, $y = 0$. Viscous corrections to $f_1$ and $f_2$ that account for the acoustic boundary layer at the particle surface \citep{settnesForcesActingSmall2012} are not retained. This is consistent with $\delta_\nu / R_\mathrm{p} \leq 0.07$ for the particles of this study, where $\delta_\nu = \sqrt{2\nu_\mathrm{f}/\omega} = \SI{3.3}{\micro\meter}$ is the viscous penetration depth at $\SI{30}{\kilo\hertz}$.

\subsubsection{Drag force}

Beyond the Stokes regime, the drag force on a sphere is modelled with the Clift--Gauvin correlation \citep{cliftBubblesDropsParticles2013}
\begin{equation}
  \vm{F}_\text{drag}
  = \frac{1}{2} C_\mathrm{D} \rho_\mathrm{f} A_\mathrm{p} \, \norm{\vm{u}_\mathrm{r}} \, \vm{u}_\mathrm{r},
  \qquad
  C_\mathrm{D} = \frac{24}{\Reynolds_\mathrm{p}}
        \left( 1 + 0.15 \, \Reynolds_\mathrm{p}^{0.687} \right)
      + \frac{0.42}{1 + 42500 \, \Reynolds_\mathrm{p}^{-1.16}},
  \label{eq:drag}
\end{equation}
where $A_\mathrm{p} = \pi d_\mathrm{p}^2 / 4$ is the projected area and $\vm{u}_\mathrm{r} = \vm{u}_\mathrm{f}(\vm{x}_\mathrm{p}) - \vm{u}_\mathrm{p}$ is the slip velocity evaluated at the particle centroid. The correlation recovers the Stokes drag ($C_\mathrm{D} = 24/\Reynolds_\mathrm{p}$) for $\Reynolds_\mathrm{p} \to 0$ and remains accurate up to $\Reynolds_\mathrm{p} \approx 3\times10^5$. Particle-resolved simulations of flow past a sphere confirm it over $\Reynolds_\mathrm{p} \approx 0.1$ to $200$ \citep{daunaisExtensiveStudyShear2023}.

\subsubsection{Virtual mass force}

Accelerating a particle in a fluid requires accelerating the surrounding fluid mass. This added-inertia effect is captured by the virtual (added) mass force, written here in the form derived by \citet{autonForceExertedBody1988} for a body in unsteady non-uniform flow:
\begin{equation}
  \vm{F}_\text{VM}
  = C_\text{VM} \, m_\mathrm{f}
    \left( \frac{D\vm{u}_\mathrm{f}}{Dt}\bigg|_{\vm{x}_\mathrm{p}} - \dot{\vm{u}}_\mathrm{p} \right),
  \label{eq:vm}
\end{equation}
where $m_\mathrm{f} = \pi d_\mathrm{p}^3 \rho_\mathrm{f}/6$ is the fluid mass displaced by the particle, $C_\text{VM} = 0.5$ for a sphere, and $D(\cdot)/Dt$ denotes the material derivative following the fluid. It matters when the density ratio $\rho_\mathrm{p}/\rho_\mathrm{f}$ is close to $1$ and the acceleration of the particle is large, both of which hold here, with $\rho_\mathrm{p}/\rho_\mathrm{f} = 1.05$.

\subsubsection{Basset history force}
\label{sec:basset}

The history force accounts for the diffusion of the vorticity generated by the unsteady motion of the particle. It is a memory integral over the past relative acceleration~\citep{maxeyEquationMotionSmall1983},
\begin{equation}
  \vm{F}_\text{Basset}
  = \frac{3}{2} d_\mathrm{p}^2 \sqrt{\pi \rho_\mathrm{f} \mu}
    \int_{-\infty}^{t}
      K(t - \tau;\, \Reynolds_\mathrm{p}) \, \dot{\vm{u}}_\mathrm{r}(\tau) \, \mathrm{d}\tau,
  \label{eq:basset_full}
\end{equation}
where $\vm{u}_\mathrm{r}(\tau) = \vm{u}_\mathrm{f}(\vm{x}_\mathrm{p},\tau) - \vm{u}_\mathrm{p}(\tau)$ is the slip velocity at past time $\tau$ and $K$ is the kernel of the history force. In the Stokes limit, $\Reynolds_\mathrm{p} \to 0$, the kernel reduces to the Basset kernel $K(\tau) = \tau^{-1/2}$, which gives the classical expression of the history force~\citep{bassetMotionSphereViscous1888}. At finite particle Reynolds number the kernel is corrected following \citet{meiFlowSphereOscillation1992} and \citet{meiFlowDueOscillating1994},
\begin{equation}
  K(\tau;\, r_i) = t_\mathrm{M}^{-1/2} \left[ \left( \frac{\tau}{t_\mathrm{M}} \right)^{1/(2c_1)} + r_i \, \frac{\tau}{t_\mathrm{M}} \right]^{-c_1},
  \label{eq:mei_kernel}
\end{equation}
with $c_1 = 2$ and
\begin{equation}
  r_i = \left( \frac{g_\mathrm{ref}}{g(\Reynolds_\mathrm{p})} \right)^{3/2},
  \qquad
  g(\Reynolds_\mathrm{p}) = \frac{0.75 + 0.105\,\Reynolds_\mathrm{p}}{\Reynolds_\mathrm{p}},
  \label{eq:mei_ri}
\end{equation}
where $g_\mathrm{ref}$ is evaluated at the particle Reynolds number of the undamped first approach to the node and $t_\mathrm{M} = (d_\mathrm{p}^2/4\nu_\mathrm{f})\,(256/\pi)^{1/3}\,g_\mathrm{ref}^2$ is the corresponding time scale. The kernel reduces to the Basset kernel for $\tau \ll t_\mathrm{M}$, and the parameter $r_i$ grows with $\Reynolds_\mathrm{p}$, so the memory shortens at higher slip velocities. The Reynolds number in $r_i$ is that of the slip velocity at the current time $t$.

The memory integral is evaluated through a sum-of-exponentials approximation of this kernel, described with the time integration in \S\,\ref{sec:numerics}.

\subsubsection{Buoyancy}
\label{sec:buoy}

Weight and buoyancy are carried as a single body force, 
\begin{equation}
  \vm{F}_\text{buoy} = (\rho_\mathrm{p} - \rho_\mathrm{f}) \, V_\mathrm{p} \, \vm{g},
  \label{eq:buoy}
\end{equation}
where $\vm{g}$ is the gravitational acceleration vector. For polystyrene in water the net force is directed along $\vm{g}$, with a reduced density $\rho_\mathrm{p} - \rho_\mathrm{f} = \SI{50}{\kilogram\per\cubic\meter}$. Its orientation relative to the acoustic axis is set by the three cases of \S\,\ref{sec:gravity_cases}.

\subsubsection{Lift forces}
\label{sec:lift}\label{sec:saffman}

The background flow is sheared, so the equation of motion~\eqref{eq:eom} includes two lift forces. The shear-induced lift of \citet{saffmanLiftSmallSphere1965} carries the finite-Reynolds correction $C_\mathrm{s}(\Reynolds_\mathrm{p}, \beta)$ of \citet{meiApproximateExpressionShear1992}, and the Magnus lift acts on the rotation of the particle relative to the fluid~\citep{rubinowTransverseForceSpinning1961},
\begin{align}
  \vm{F}_\text{Saff} &= 1.61 \, C_\mathrm{s} \, d_\mathrm{p}^2 \sqrt{\frac{\mu \rho_\mathrm{f}}{\lVert \vm{\omega}_\mathrm{f} \rVert}} \; \left( \vm{u}_\mathrm{r} \times \vm{\omega}_\mathrm{f} \right),
  \label{eq:saffman} \\
  \vm{F}_\text{Magnus} &= \frac{\pi}{8} \, d_\mathrm{p}^3 \, \rho_\mathrm{f} \left( \vm{u}_\mathrm{r} \times \left( \vm{\Omega} - \tfrac{1}{2}\vm{\omega}_\mathrm{f} \right) \right),
  \label{eq:magnus} \\
  I_\mathrm{p} \, \dot{\vm{\Omega}} &= -\,8\pi\mu R_\mathrm{p}^3 \left( \vm{\Omega} - \tfrac{1}{2}\vm{\omega}_\mathrm{f} \right),
  \label{eq:spin}
\end{align}
where $\vm{\omega}_\mathrm{f} = \vm{\nabla} \times \vm{u}_\mathrm{f}$ is the fluid vorticity at the particle centre, $\beta = d_\mathrm{p} \lVert \vm{\omega}_\mathrm{f} \rVert / (2 \lVert \vm{u}_\mathrm{r} \rVert)$ the dimensionless shear, $\vm{\Omega}$ the particle's angular velocity and $I_\mathrm{p} = m_\mathrm{p} d_\mathrm{p}^2/10$ its moment of inertia. The viscous torque relaxes $\vm{\Omega}$ towards half the local vorticity over $\tau_\text{rot} = \rho_\mathrm{p} d_\mathrm{p}^2/60\mu$~\citep{happelLowReynoldsNumber1983}. The contribution of these two lift forces is assessed in \S\,\ref{sec:val_eac}.

\subsection{Focusing time}
\label{sec:val_criterion}

Both the comparison against the PR-DNS (\S\,\ref{sec:validation}) and the parametric study (\S\,\ref{sec:results}) reduce each trajectory to a single focusing time $t_\mathrm{focus}$, defined in the same way at every particle diameter.

Focusing is declared at the first instant the normalised total mechanical energy in the acoustic direction falls below a threshold $\varepsilon_\mathrm{E}$,
\begin{equation}
  \frac{T_y + U_\text{Gor'kov}(y)}{U_\text{Gor'kov}(y_0)} < \varepsilon_\mathrm{E},
  \qquad T_y = \tfrac{1}{2}(m_\mathrm{p} + C_\mathrm{VM}\,m_\mathrm{f})\,\dot{y}^2,
  \label{eq:focus_energy}
\end{equation}
where $U_\text{Gor'kov}$ is the Gor'kov potential \eqref{eq:gorkov}, measured from its value at the node, and $y_0$ is the initial position. The threshold is $\varepsilon_\mathrm{E} = 0.05$ throughout this paper, and its effect on the agreement of the two models is examined in appendix~\ref{app:criterion}. A trajectory that never satisfies it within its integration horizon is reported as not focusing. Unlike the position, this energy decays almost monotonically, and its normalisation by the initial potential removes the particle volume from the definition.

%% file: 3-numerical-method.tex
Two numerical models are compared: the PPM of \S\,\ref{sec:rom}, integrated in time as a system of ordinary differential equations, and PR-DNS of the same configuration, which serve as the reference.

\subsection{Numerical integration of the point-particle model}
\label{sec:numerics}

Every term of \eqref{eq:eom} except the history force depends only on the current position, velocity and angular velocity of the particle. Evaluating the memory integral~\eqref{eq:basset_full} as written would mean storing and re-integrating the whole acceleration history at every step, which is prohibitive over the long transients considered here. The Mei kernel is instead approximated by a sum of $N = 16$ exponentials~\citep{vanhinsbergEfficientSecondOrder2011} with fixed decay rates $\beta_k$ and Reynolds-dependent weights $\alpha_k(r_i)$,
\begin{equation}
  K(\tau;\, r_i) \approx \sum_{k=1}^{N} \alpha_k(r_i) \, e^{-\beta_k \tau}.
  \label{eq:soe}
\end{equation}
The $\beta_k$ are distributed logarithmically over eight orders of magnitude, and the $\alpha_k$ are fitted beforehand by non-negative least squares at a set of $r_i$ and interpolated during the integration. Each exponential turns the memory integral into a running integral that obeys an ordinary differential equation,
\begin{equation}
  \vm{I}_k(t) = \int_{-\infty}^{t} e^{-\beta_k(t-\tau)} \dot{\vm{u}}_\mathrm{r}(\tau) \, \mathrm{d}\tau,
  \qquad
  \frac{\mathrm{d}\vm{I}_k}{\mathrm{d}t} = -\beta_k \vm{I}_k + \dot{\vm{u}}_\mathrm{r},
  \label{eq:running_integrals}
\end{equation}
so that
\begin{equation}
  \vm{F}_\text{Basset} \approx \frac{3}{2} d_\mathrm{p}^2 \sqrt{\pi \rho_\mathrm{f} \mu} \sum_{k=1}^{N} \alpha_k(r_i) \, \vm{I}_k(t).
  \label{eq:basset_soe}
\end{equation}
Because the $\beta_k$ are fixed, a change of $\Reynolds_\mathrm{p}$ only changes the $\alpha_k$ and never the integrals themselves. The history force thereby becomes $3N$ auxiliary states, appended to the position and velocity of the particle and, where the flow is rotational, to its angular velocity~\eqref{eq:spin}. The right-hand side of the augmented system then depends only on its current state.

Since the $\beta_k$ span eight orders of magnitude, these ordinary differential equations are stiff. They are integrated with the adaptive LSODA method~\citep{petzoldAutomaticSelectionMethods1983}, which switches between non-stiff Adams and stiff backward-differentiation formulas as the solution requires. Its tolerances are given with the scripts of the data archive~\citep{lamoucheDataAcousticFocusing2026}.

\subsection{Particle-resolved direct numerical simulation}
\label{sec:prdns}

The PR-DNS resolve the flow around the particle and obtain the hydrodynamic force by integrating the fluid stress on its surface. These simulations are carried out with the open-source finite element solver Lethe~\citep{alphoniusLethe10OpenSource2025, blaisLetheOpensourceParallel2020}, built on the deal.II library~\citep{arndtDealIILibraryVersion2026}, using the sharp-interface immersed boundary method of \citet{barbeauDevelopmentHighorderContinuous2022, barbeauHighorderMovingImmersed2024}. This framework has been used extensively in the study of the flow around a few spheres~\citep{barbeauHighorderMovingImmersed2024, barbeau2024solid}. The particle is a sharp immersed boundary on a non-conforming background mesh, so that the boundary layer on its surface, its finite size and its interaction with the duct walls are resolved.

The particle motion is two-way coupled to the flow, and the acoustic radiation force~\eqref{eq:farf} is imposed on it as an external body force, as in the PPM. Each PR-DNS solves the configuration of \S\,\ref{sec:setup}, starting from the developed duct flow with the particle released at $y_0$ with the flow, and follows the particle until it comes to rest at the pressure node or the simulated time ends.

%% file: 4-validation.tex
\label{sec:validation}\label{sec:val_setup}

The PPM is compared with PR-DNS of the configuration of figure~\ref{fig:rom_schematic} and table~\ref{tab:properties}, for a particle of diameter $d_\mathrm{p} = \SI{2.5}{\milli\meter}$ without gravity (case~(i) of \S\,\ref{sec:gravity_cases}). Both impose the acoustic radiation force~\eqref{eq:farf} and the same initial condition, so the two models differ only in the hydrodynamic forces acting on the particle. The comparison covers $E_\mathrm{ac}$ from $0.01$ to $\SI{100}{\joule\per\cubic\meter}$.

Two quantities measure the difference between a trajectory $y_\mathrm{a}(t)$ of the PPM or of one of its variants and the trajectory $y_\mathrm{DNS}(t)$ of the PR-DNS. They are the relative error of the focusing time and the discrepancy of the position over the time common to the two trajectories,
\begin{equation}
  e_t = \frac{t_{\mathrm{focus},\mathrm{a}} - t_{\mathrm{focus},\mathrm{DNS}}}{t_{\mathrm{focus},\mathrm{DNS}}},
  \qquad
  D = \frac{\int_0^{T} \lvert y_\mathrm{a} - y_\mathrm{DNS} \rvert \, \mathrm{d}t}{\int_0^{T} \lvert y_\mathrm{DNS} \rvert \, \mathrm{d}t},
  \label{eq:discrepancy}
\end{equation}
where $T$ is the end of the shorter of the two trajectories.

\subsection{Mesh of the PR-DNS}
\label{sec:mesh-sensitivity}

\begin{figure}
  \centering
  \begin{subfigure}[t]{0.49\linewidth}
    \centering
    \includegraphics[width=\linewidth]{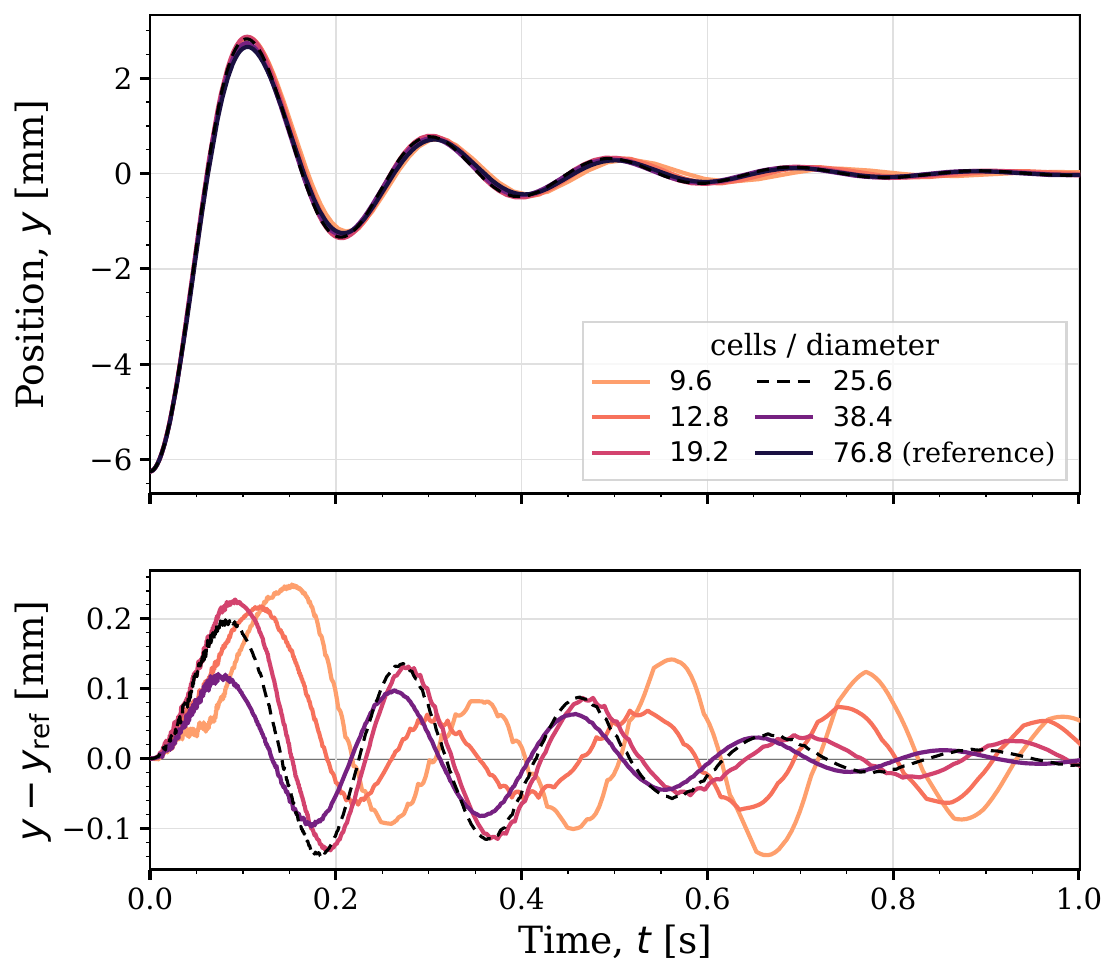}
    \caption{}
    \label{fig:val_sens_strong}
  \end{subfigure}\hfill
  \begin{subfigure}[t]{0.49\linewidth}
    \centering
    \includegraphics[width=\linewidth]{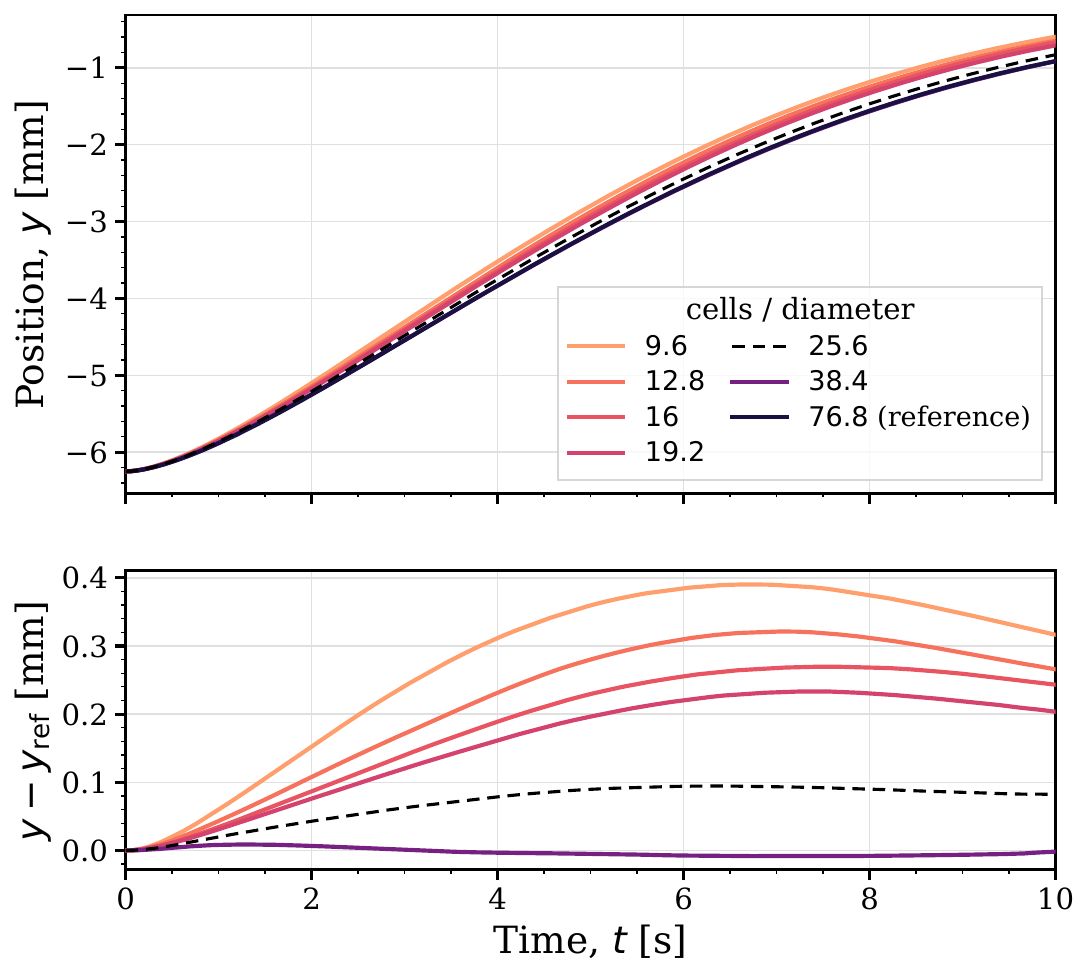}
    \caption{}
    \label{fig:val_sens_crit}
  \end{subfigure}
  \caption{Transverse position $y(t)$ of the PR-DNS at $d_\mathrm{p} = \SI{2.5}{\milli\meter}$ and a CFL number of $1$, for $9.6$ to $76.8$ cells per particle diameter, and its difference $y - y_\mathrm{ref}$ from the finest mesh: (a)~$E_\mathrm{ac} = \SI{100}{\joule\per\cubic\meter}$ and (b)~$E_\mathrm{ac} = \SI{0.044}{\joule\per\cubic\meter}$. The dashed line is the mesh used in this work.}
  \label{fig:val_sensitivity}
\end{figure}

The PR-DNS uses $Q_1Q_1$ elements, a second-order immersed-boundary stencil and a second-order backward differentiation formula for time integration. The mesh is refined adaptively around the particle, up to $0.75\,d_\mathrm{p}$ from its centre, to a cell size $h$ such that $d_\mathrm{p}/h = 25.6$, referred to as $25.6$ cells per particle diameter. The time step is set by a Courant--Friedrichs--Lewy (CFL) number of $1$. Figure~\ref{fig:val_sensitivity} justifies this mesh by refining it from $9.6$ to $76.8$ cells per particle diameter at $E_\mathrm{ac} = \SI{100}{\joule\per\cubic\meter}$ (figure~\ref{fig:val_sensitivity}(\textit{a})), for which the particle oscillates about the node, and at $\SI{0.044}{\joule\per\cubic\meter}$ (figure~\ref{fig:val_sensitivity}(\textit{b})), for which it approaches the node without overshoot. Applied to the mesh used, with the finest mesh in place of the PR-DNS, \eqref{eq:discrepancy} gives $D = \SI{5}{\percent}$ at \SI{100}{\joule\per\cubic\meter} and \SI{2}{\percent} at \SI{0.044}{\joule\per\cubic\meter}.

\subsection{Contribution of each force}
\label{sec:val_eac}

\begin{figure}
  \centering
  \begin{subfigure}[b]{0.49\linewidth}
    \centering
    \includegraphics[width=\linewidth]{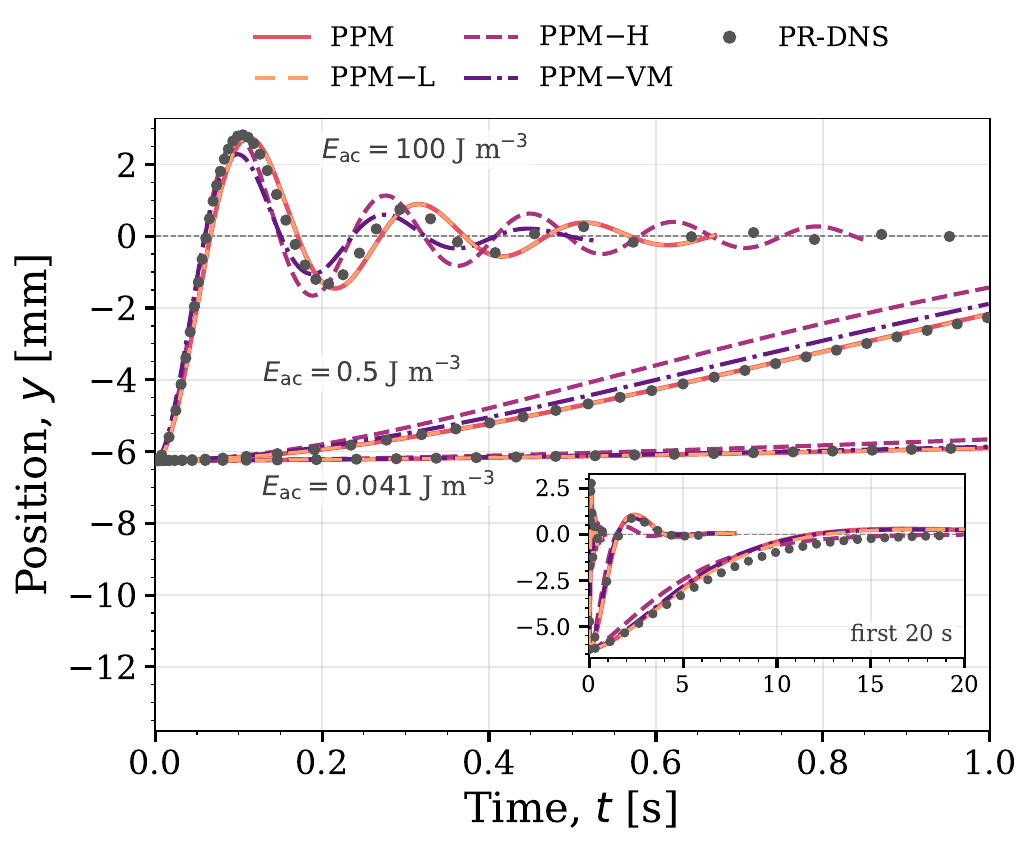}
    \caption{}
    \label{fig:val_ablation_pos}
  \end{subfigure}\hfill
  \begin{subfigure}[b]{0.49\linewidth}
    \centering
    \includegraphics[width=\linewidth]{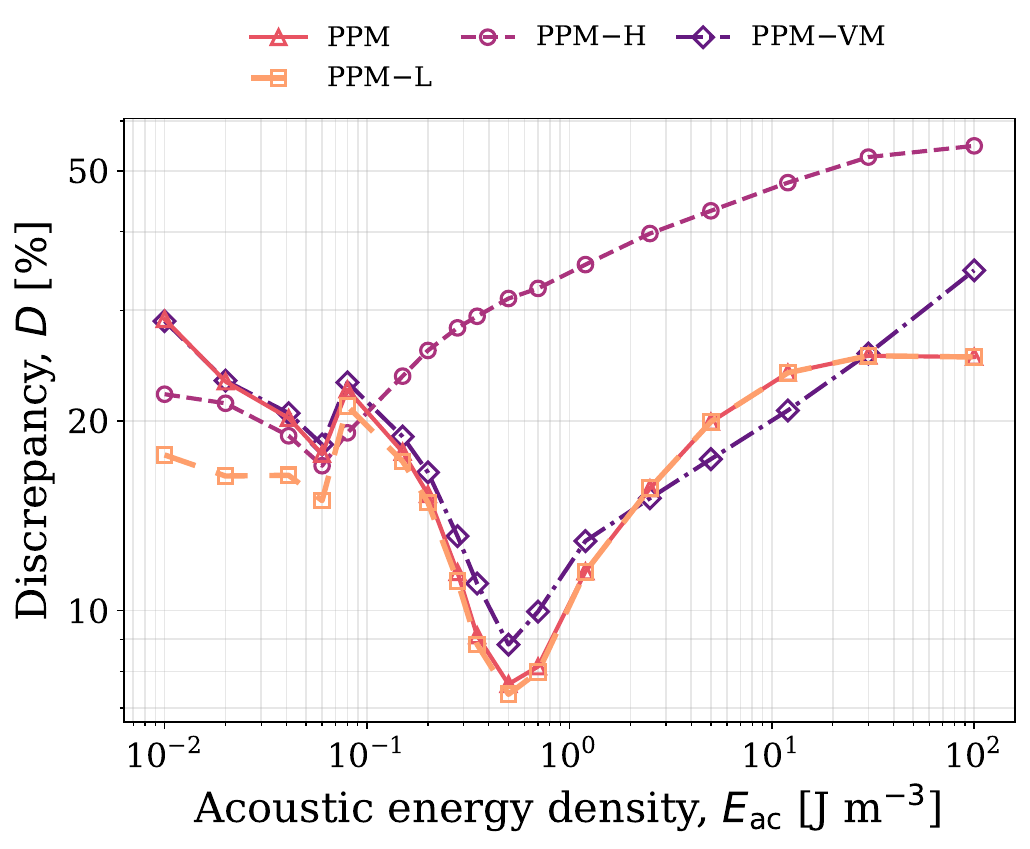}
    \caption{}
    \label{fig:val_ablation_D}
  \end{subfigure}
  \caption{PPM, its three variants (table~\ref{tab:ablation}) and PR-DNS at $d_\mathrm{p} = \SI{2.5}{\milli\meter}$. (a)~Transverse position $y(t)$ at $E_\mathrm{ac} = 0.041$, $0.5$ and $\SI{100}{\joule\per\cubic\meter}$. The inset shows the first $\SI{20}{\second}$. (b)~Discrepancy $D$~\eqref{eq:discrepancy} against the PR-DNS at every $E_\mathrm{ac}$.}
  \label{fig:val_ablation}
\end{figure}

The comparison is repeated with the variants of the PPM defined in table~\ref{tab:ablation}, each of which removes one force from the PPM of \S\,\ref{sec:rom}. Each variant is compared with the PR-DNS through the discrepancy $D$ of its trajectory at every $E_\mathrm{ac}$ (figure~\ref{fig:val_ablation}(\textit{b})) and through its overshoot of the node (figure~\ref{fig:val_ablation}(\textit{a})).

At $E_\mathrm{ac} = \SI{100}{\joule\per\cubic\meter}$, \PPMh{} and \PPMvm{} oscillate with a shorter period than the PR-DNS and are out of phase with it after the first crossing of the node. The PPM is closer to the PR-DNS in both period and phase (figure~\ref{fig:val_ablation}(\textit{a})). \PPMvm{} also shows a smaller overshoot (table~\ref{tab:ablation}). The history force and the virtual mass force are therefore both needed to reproduce the period and the phase of the oscillation.

The $D$ of \PPMh{} increases with $E_\mathrm{ac}$, from \SI{24}{\percent} at \SI{0.15}{\joule\per\cubic\meter} to \SI{55}{\percent} at \SI{100}{\joule\per\cubic\meter}. For $E_\mathrm{ac} < \SI{e-1}{\joule\per\cubic\meter}$, the PPM, \PPMh{} and \PPMvm{} are close to one another, and \PPMl{} differs from them the most (figure~\ref{fig:val_ablation}(\textit{b})).

\PPMl{} has a lower $D$ than the PPM, \SI{16}{\percent} against \SI{20}{\percent} at $\SI{0.041}{\joule\per\cubic\meter}$ (table~\ref{tab:ablation}), and the same $D$ above $\SI{e-1}{\joule\per\cubic\meter}$. Over the particle diameters and $E_\mathrm{ac}$ of table~\ref{tab:properties}, the focusing times of the PPM and of \PPMl{} differ by less than \SI{2}{\percent} in \SI{99}{\percent} of the simulations. The lift forces are therefore omitted, and the PPM denotes \PPMl{} in the remainder of this work.

\begin{table}
  \centering
  \begin{tabular}{lccccccc}
    & \multicolumn{3}{c}{Forces included} & \multicolumn{3}{c}{$D$ (\si{\percent}) at $E_\mathrm{ac}$ (\Jm)} & Overshoot \\
    Model & history & virtual mass & lift & $0.041$ & $0.5$ & $100$ & (\si{\percent}) \\[3pt]
    PPM      & \checkmark & \checkmark & \checkmark & $20$ & $7.6$ & $25$ & $44$ \\
    \PPMl{}  & \checkmark & \checkmark &            & $16$ & $7.4$ & $25$ & $44$ \\
    \PPMh{}  &            & \checkmark & \checkmark & $19$ & $31$  & $55$ & $44$ \\
    \PPMvm{} & \checkmark &            & \checkmark & $21$ & $8.8$ & $35$ & $37$ \\[6pt]
    PR-DNS   &            &            &            &      &      &      & $45$ \\
  \end{tabular}
  \caption{The PPM and its three variants compared with the PR-DNS at $d_\mathrm{p} = \SI{2.5}{\milli\meter}$. Every model includes the acoustic radiation force and the drag force. $D$ is the discrepancy~\eqref{eq:discrepancy} at the three $E_\mathrm{ac}$ of figure~\ref{fig:val_ablation}(\textit{a}). The overshoot is the maximum of $y/\lvert y_0 \rvert$ after the first crossing of the node, at $E_\mathrm{ac} = \SI{100}{\joule\per\cubic\meter}$.}
  \label{tab:ablation}
\end{table}

\subsection{Focusing time}
\label{sec:val_trajectories}

\begin{figure}
  \centering
  \begin{subfigure}[b]{0.49\linewidth}
    \centering
    \includegraphics[width=\linewidth]{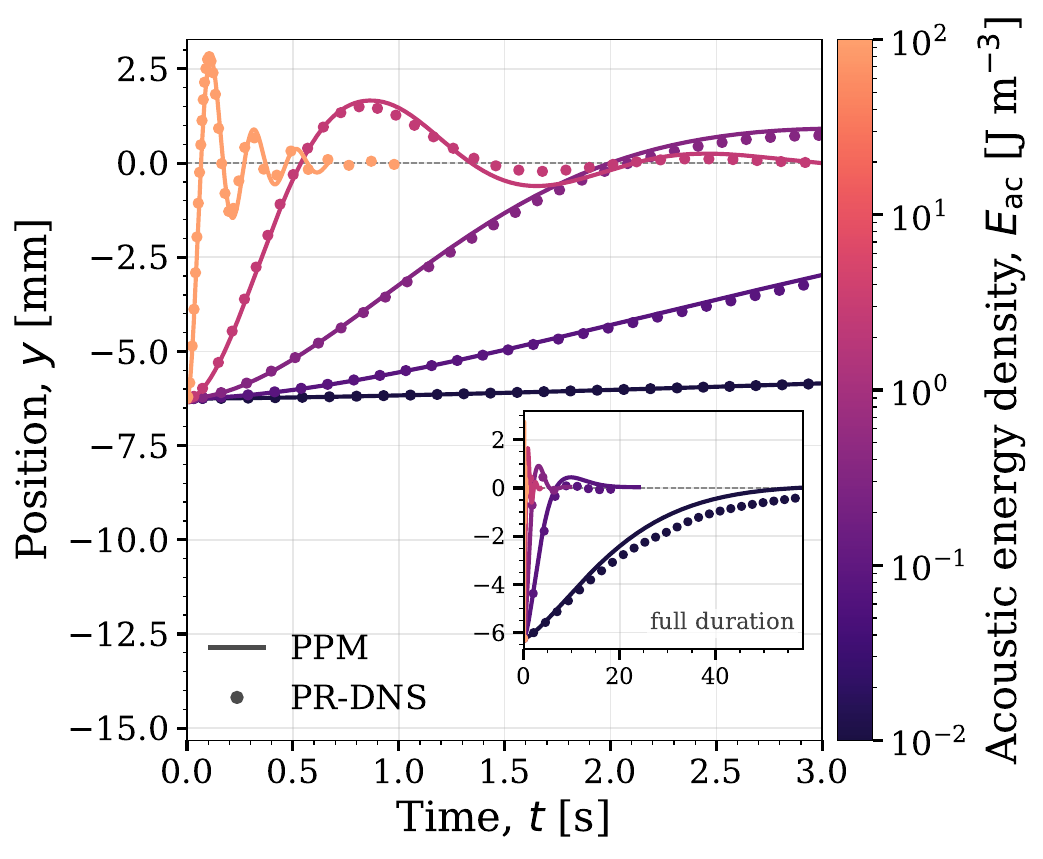}
    \caption{}
    \label{fig:val_eac_pos}
  \end{subfigure}\hfill
  \begin{subfigure}[b]{0.49\linewidth}
    \centering
    \includegraphics[width=\linewidth]{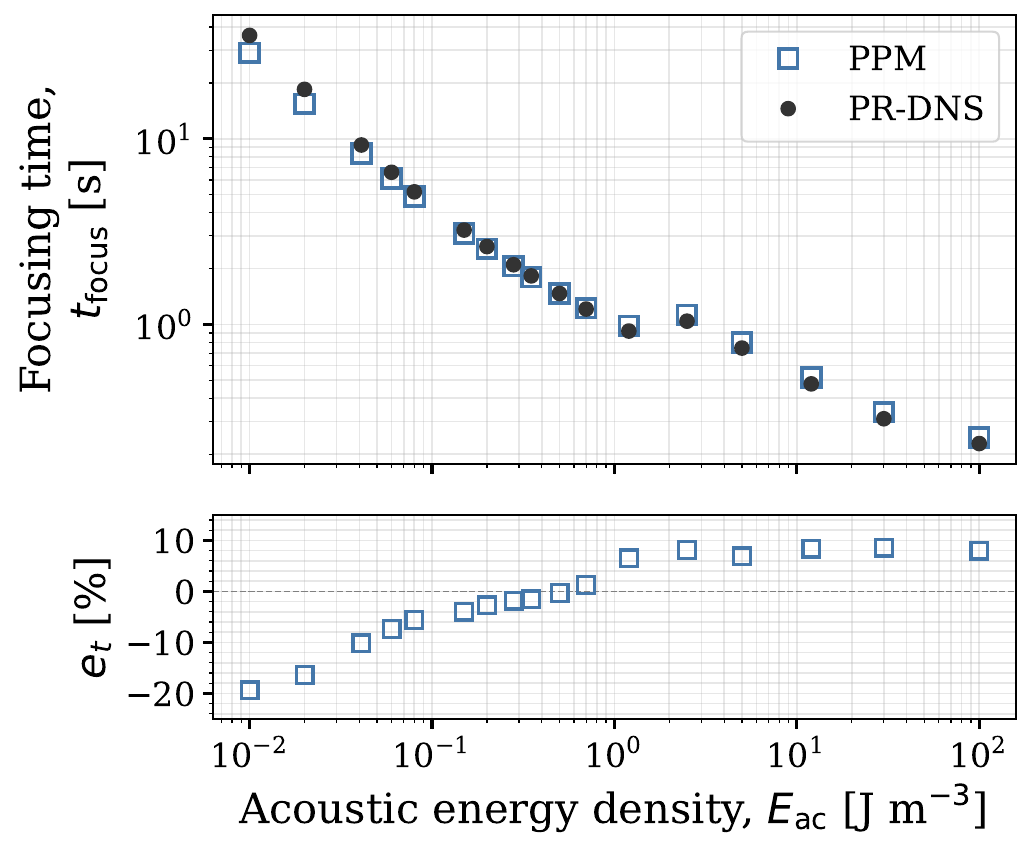}
    \caption{}
    \label{fig:val_eac_tsettle}
  \end{subfigure}
  \caption{PPM and PR-DNS at $d_\mathrm{p} = \SI{2.5}{\milli\meter}$ without gravity. (a)~Transverse position $y(t)$ at five values of $E_\mathrm{ac}$, with the PPM as lines and the PR-DNS as markers. The inset shows the complete duration. (b)~Focusing time $t_\mathrm{focus}$ against $E_\mathrm{ac}$, and relative error $e_t$ of the PPM against the PR-DNS~\eqref{eq:discrepancy}.}
  \label{fig:val_eac}
\end{figure}

Figure~\ref{fig:val_eac}(\textit{a}) compares the trajectories of the PPM and of the PR-DNS, and figure~\ref{fig:val_eac}(\textit{b}) their focusing times. The PPM reproduces the focusing time within \SI{10}{\percent} for $E_\mathrm{ac} \geq \SI{0.06}{\joule\per\cubic\meter}$. The sign of the error depends on $E_\mathrm{ac}$. For $E_\mathrm{ac} \leq \SI{0.5}{\joule\per\cubic\meter}$ the PPM focuses before the PR-DNS, and the error grows as $E_\mathrm{ac}$ decreases, up to \SI{19}{\percent} at \SI{0.01}{\joule\per\cubic\meter}, where the particle approaches the node without overshoot. The PPM therefore underestimates the damping of this approach for a \SI{2.5}{\milli\meter} particle. For $E_\mathrm{ac} \geq \SI{1.2}{\joule\per\cubic\meter}$ the PPM focuses after the PR-DNS, with an almost constant bias of \SI{6}{\percent} to \SI{9}{\percent}.

In both models the focusing time increases between $E_\mathrm{ac} = 1.2$ and $\SI{2.5}{\joule\per\cubic\meter}$. This increase occurs because the first overshoot of the node becomes large enough for the energy ratio of~\eqref{eq:focus_energy} to remain above $\varepsilon_\mathrm{E}$ after the first crossing of the node.

%% file: 5-results.tex
\label{sec:results}

The PPM is applied to the configuration of \S\,\ref{sec:setup} over particle diameters from $\SI{100}{\micro\meter}$ to $\SI{5}{\milli\meter}$ and acoustic energy densities from $0.1$ to $\SI{e4}{\joule\per\cubic\meter}$, both distributed logarithmically. The focusing time and the acoustic energy density are made dimensionless as
\begin{equation}
  t^* = \frac{t_\mathrm{focus}}{\tau_\mathrm{vm}},
  \qquad
  \tau_\mathrm{vm} = \frac{(\rho_\mathrm{p} + \rho_\mathrm{f}/2)\, d_\mathrm{p}^2}{18\mu},
  \qquad
  E^* = \frac{E_\mathrm{ac}}{E_\mathrm{ref}},
  \qquad
  E_\mathrm{ref} = \frac{108\,\mu^2 \lvert y_0 \rvert}{(\rho_\mathrm{p} + \rho_\mathrm{f}/2)\, d_\mathrm{p}^4\, k\, \Phi},
  \label{eq:dimless}
\end{equation}
where $\tau_\mathrm{vm}$ is the Stokes relaxation time of the particle with its virtual mass. $E_\mathrm{ref}$ is the acoustic energy density at which the maximum radiation force~\eqref{eq:farf} balances the Stokes drag at the velocity $\lvert y_0 \rvert/\tau_\mathrm{vm}$. A particle that migrates to the node at the velocity for which the drag balances the radiation force, its migration velocity, then has $t^* = 1/E^*$ with the Stokes drag.

\subsection{Mass-spring-damper analogy}
\label{sec:msd}

The relation $t^* = 1/E^*$ no longer holds when the inertia of the particle is not negligible. Linearised about the node, where $\sin(2ky) \approx 2ky$, the equation of motion~\eqref{eq:eom} is that of a mass-spring-damper system,
\begin{equation}
  m_\text{eff}^\text{total}\,\ddot{y} + c_\text{eff}\,\dot{y} + k_\mathrm{a}\,y = 0,
  \label{eq:msd}
\end{equation}
with
\begin{align}
  k_\mathrm{a} &= 6 V_\mathrm{p} k^2 E_\mathrm{ac} \Phi,
  \label{eq:msd_ka} \\
  m_\text{eff}^\text{total} &= m_\mathrm{p} + C_\text{VM}\, m_\mathrm{f}
      + \underbrace{\frac{3\pi}{2\sqrt{2}}\, d_\mathrm{p}^2 \sqrt{\frac{\rho_\mathrm{f}\mu}{\omega_\mathrm{n}}}}_{m_\text{Basset}},
  \label{eq:msd_meff} \\
  c_\text{eff} &= 3\pi\mu d_\mathrm{p}
      + \underbrace{\frac{3\pi}{2\sqrt{2}}\, d_\mathrm{p}^2 \sqrt{\rho_\mathrm{f}\mu\omega_\mathrm{n}}}_{c_\text{Basset}}.
  \label{eq:msd_ceff}
\end{align}
The acoustic stiffness $k_\mathrm{a}$ is the slope of the radiation force~\eqref{eq:farf} at the node. The terms $m_\text{Basset}$ and $c_\text{Basset}$ are the parts of the history force~\eqref{eq:basset_full} with the Basset kernel in phase with the acceleration and with the velocity, for a sinusoidal motion of angular frequency $\omega_\mathrm{n}$~\citep{landauFluidMechanics1987}. The drag~\eqref{eq:drag} is linearised at zero slip velocity, where it reduces to its Stokes value $3\pi\mu d_\mathrm{p}$. This gives the damping ratio in closed form. The natural frequency and the damping ratio are
\begin{equation}
  \omega_\mathrm{n} = \sqrt{\frac{k_\mathrm{a}}{m_\text{eff}^\text{total}}},
  \qquad
  \zeta = \frac{c_\text{eff}}{2\sqrt{k_\mathrm{a}\,m_\text{eff}^\text{total}}},
  \label{eq:zeta}
\end{equation}
where $\omega_\mathrm{n}$ is solved iteratively, because $m_\text{Basset}$ depends on it.

The acoustic stiffness is proportional to $E_\mathrm{ac}$, so $\zeta$ decreases as $E_\mathrm{ac}$ increases. For $\zeta > 1$ the particle approaches the node without crossing it, and for $\zeta < 1$ it crosses the node and oscillates about it with a decreasing amplitude, the residual oscillation. Critical damping, $\zeta = 1$, therefore occurs at the lowest acoustic energy density at which the particle crosses the node. Written with the Womersley number $\textit{Wo}_\mathrm{n} = d_\mathrm{p}\sqrt{\omega_\mathrm{n}/\nu_\mathrm{f}}$, it gives the critical acoustic energy density in closed form,
\begin{equation}
  \left(\tilde{\rho} + \tfrac{1}{2}\right)\textit{Wo}_\mathrm{n}^2 + \frac{9}{2\sqrt{2}}\,\textit{Wo}_\mathrm{n} - 9 = 0,
  \qquad
  E_\mathrm{ac}^\mathrm{crit} = \frac{\mu^2\,\textit{Wo}_\mathrm{n}^4}{6\rho_\mathrm{f} k^2 \Phi\, d_\mathrm{p}^4}\left[\tilde{\rho} + \frac{1}{2} + \frac{9}{\sqrt{2}\,\textit{Wo}_\mathrm{n}}\right],
  \label{eq:e_crit}
\end{equation}
with $\tilde{\rho} = \rho_\mathrm{p}/\rho_\mathrm{f}$. The first relation involves $\tilde{\rho}$ alone, so every particle of a given material is critically damped at the same $\textit{Wo}_\mathrm{n}$, $1.6$ for polystyrene in water. $E_\mathrm{ac}^\mathrm{crit}$ then varies as $d_\mathrm{p}^{-4}$, like $E_\mathrm{ref}$, so critical damping occurs at the single value $E^*_\mathrm{crit} = 0.11$. At critical damping the history force provides \SI{72}{\percent} of $m_\text{eff}^\text{total}$ and \SI{36}{\percent} of $c_\text{eff}$, and without it $E^*_\mathrm{crit}$ is $1/2\pi$, a factor of $1.5$ higher. For polystyrene in water at $\SI{30}{\kilo\hertz}$, $E_\mathrm{ac}^\mathrm{crit} d_\mathrm{p}^4 = \SI{1.7e-12}{\joule\meter}$. At $\SI{2.5}{\milli\meter}$ this is $\SI{0.044}{\joule\per\cubic\meter}$, and the PR-DNS of \S\,\ref{sec:validation} lie on both sides of it.

The analogy also estimates the focusing time without a fitted parameter. A particle with $\zeta > 1$ migrates, and $t_\text{migration}$ is the time it takes at the migration velocity to reach the distance from the node at which the criterion~\eqref{eq:focus_energy} is met. A particle with $\zeta < 1$ reaches its first overshoot after half an undamped period, $t_\text{overshoot} = \pi/\omega_\mathrm{n}$, and its residual oscillation then decays to that distance in the time $\tau_\text{decay}$, so
\begin{equation}
  t_\mathrm{est} = \max\left( t_\text{migration},\; t_\text{overshoot} + \tau_\text{decay} \right).
  \label{eq:tfocus_max}
\end{equation}
The decay time is computed with the drag~\eqref{eq:drag} and the history force of kernel~\eqref{eq:mei_kernel}, both at the Reynolds number $\rho_\mathrm{f} d_\mathrm{p} \omega_\mathrm{n} A/\mu$ of an oscillation of amplitude $A$ (appendix~\ref{app:msd_estimate}).

\subsection{Dimensionless focusing time}
\label{sec:results_tstar}

\begin{figure}
    \centering
    \includegraphics[width=\linewidth]{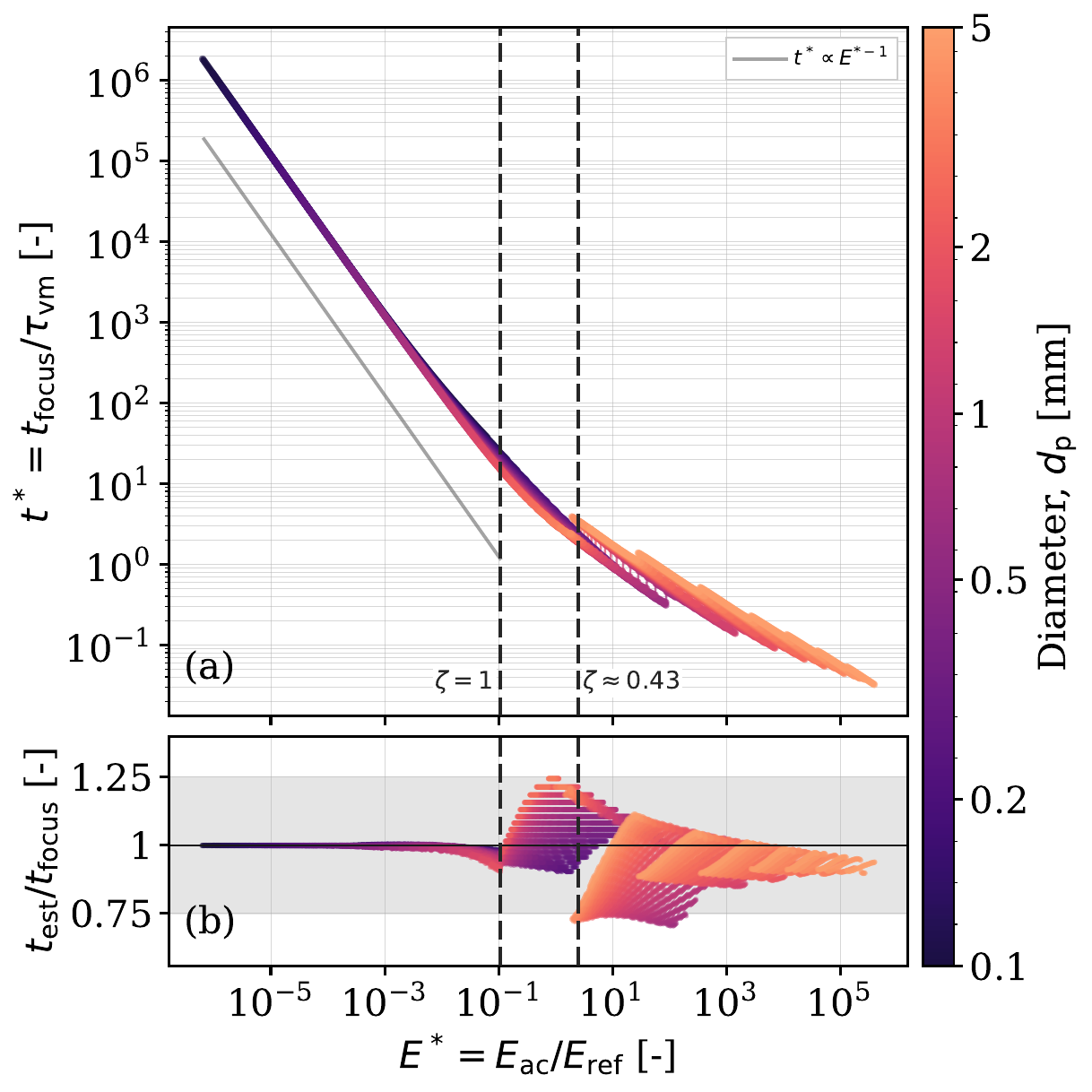}
    \caption{PPM without gravity, for diameters from $\SI{100}{\micro\meter}$ to $\SI{5}{\milli\meter}$ and $E_\mathrm{ac}$ from $0.1$ to $\SI{e4}{\joule\per\cubic\meter}$. (a)~Dimensionless focusing time $t^* = t_\mathrm{focus}/\tau_\mathrm{vm}$ against dimensionless acoustic energy density $E^* = E_\mathrm{ac}/E_\mathrm{ref}$~\eqref{eq:dimless}. The solid grey line is the scaling of the Stokes drag in the migration regime ($E^{*-1}$), offset from the curves. The vertical lines are $\zeta = 1$, at $E^* = 0.11$, and $\zeta = 0.43$, at $E^* = 2.5$, the onset of the decay regime for $\varepsilon_\mathrm{E} = 0.05$. (b)~Ratio $t_\mathrm{est}/t_\mathrm{focus}$ of the closed-form estimate~\eqref{eq:tfocus_max} to the focusing time of the PPM. The shaded area is a difference of \SI{25}{\percent}.}
    \label{fig:settling_adim}
\end{figure}

The focusing time of the PPM has two regimes (figure~\ref{fig:settling_adim}(\textit{a})). In the migration regime, $E^* < E^*_\mathrm{crit}$, the particle reaches the node at the migration velocity. The curves lie on the line of slope $-1$. In the decay regime the particle overshoots the node by more than the amplitude $A_\varepsilon = \sqrt{\varepsilon_\mathrm{E}}\,\lvert y_0 \rvert$ at which the criterion~\eqref{eq:focus_energy} is met, so the focusing time includes part of the decay of the residual oscillation. The overshoot of the analogy, $\lvert y_0 \rvert \exp(-\pi\zeta/\sqrt{1-\zeta^2})$, exceeds $A_\varepsilon$ for $\zeta < 0.43$, that is $E^* > 2.5$. Between the two regimes the particle crosses the node but focuses on its first approach.

The slope $-1$ requires the Stokes drag, which holds while the particle Reynolds number $\Reynolds_\text{ac}$ of the migration velocity at the maximum radiation force is below $1$. This bound is reached at $\SI{250}{\joule\per\cubic\meter}$ for $d_\mathrm{p} = \SI{0.1}{\milli\meter}$ and is exceeded at every $E_\mathrm{ac}$ of this study for $d_\mathrm{p} = \SI{5}{\milli\meter}$. Above it, the drag coefficient varies locally as $\Reynolds_\mathrm{p}^{n_\mathrm{D}}$, with $n_\mathrm{D} = \mathrm{d}\ln C_\mathrm{D}/\mathrm{d}\ln\Reynolds_\mathrm{p}$, so the drag varies as the slip velocity to the power $2 + n_\mathrm{D}$. The balance of this drag with the radiation force, which is proportional to $E_\mathrm{ac}$, gives a migration velocity proportional to $E_\mathrm{ac}^{1/(2+n_\mathrm{D})}$ and a focusing time proportional to $E_\mathrm{ac}^{-1/(2+n_\mathrm{D})}$. At the largest $E_\mathrm{ac}$ the curves of the smallest particles bend away from the slope $-1$, to $-0.76$ for $d_\mathrm{p} = \SI{0.1}{\milli\meter}$ (figure~\ref{fig:settling_adim}(\textit{a})).

If the drag kept its Stokes value, the damping of the residual oscillation would not depend on $E_\mathrm{ac}$. The decay time would then be fixed, and the focusing time would level off at $t^* = \ln(1/\varepsilon_\mathrm{E}) \approx 3$ as $E_\mathrm{ac}$ increases (appendix~\ref{app:msd_decay}). The PPM instead uses the drag~\eqref{eq:drag}, which grows faster than linearly with the slip velocity. The velocity of the residual oscillation increases with $E_\mathrm{ac}$, so the damping increases with $E_\mathrm{ac}$ and the focusing time of the PPM keeps decreasing (figure~\ref{fig:settling_adim}(\textit{a})). Its slope for $E^* \geq 10$ is $-0.46$ to $-0.37$ for particles from $1$ to $\SI{5}{\milli\meter}$, and doubling $E_\mathrm{ac}$ shortens the focusing time by \SI{23}{\percent} to \SI{28}{\percent}, against \SI{50}{\percent} in the migration regime with the Stokes drag. The PR-DNS of \S\,\ref{sec:validation} reach $t^* = 0.42$ at $\SI{100}{\joule\per\cubic\meter}$, seven times below $t^* = 3$.

The drag alone produces this decrease, since the focusing time of \PPMh{}, without the history force, decreases with a slope of $-0.33$ to $-0.31$ for the same diameters. The history force adds an inertia $m_\text{Basset}$, which lengthens the period of the oscillation, and a damping $c_\text{Basset}$, which shortens its decay. As $\omega_\mathrm{n}$ increases with $E_\mathrm{ac}$, $m_\text{Basset}$ decreases and $c_\text{Basset}$ increases. Compared with \PPMh{}, the history force therefore lengthens the focusing time by \SI{13}{\percent} for $1 < E^* < 100$ and shortens it by \SI{34}{\percent} for $E^* > 10^4$ (medians).

The estimate~\eqref{eq:tfocus_max} is within \SI{25}{\percent} of the focusing time of the PPM in \SI{99}{\percent} of the simulations (figure~\ref{fig:settling_adim}(\textit{b})). The estimate is earlier than the PPM in the decay regime, by \SI{5}{\percent} in the median, and its slope for the same diameters, $-0.41$ to $-0.38$, lies within the range of the PPM. The drag and the history force at the Reynolds number of the oscillation therefore account for the decrease of the focusing time with $E_\mathrm{ac}$.

\subsection{Effect of gravity}
\label{sec:results_gravity}

\begin{figure}
    \centering
    \begin{subfigure}{0.49\linewidth}
      \includegraphics[width=\linewidth]{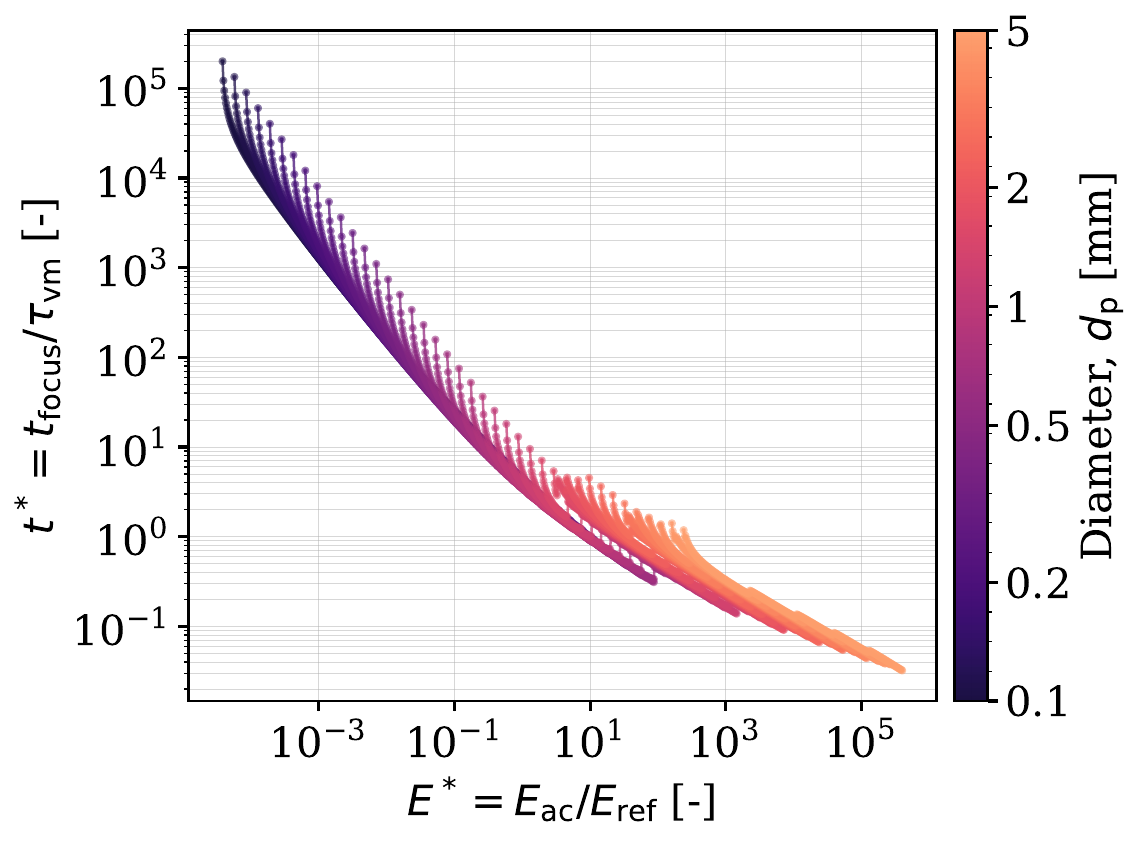}
      \caption{}
    \end{subfigure}
    \hfill
    \begin{subfigure}{0.49\linewidth}
      \includegraphics[width=\linewidth]{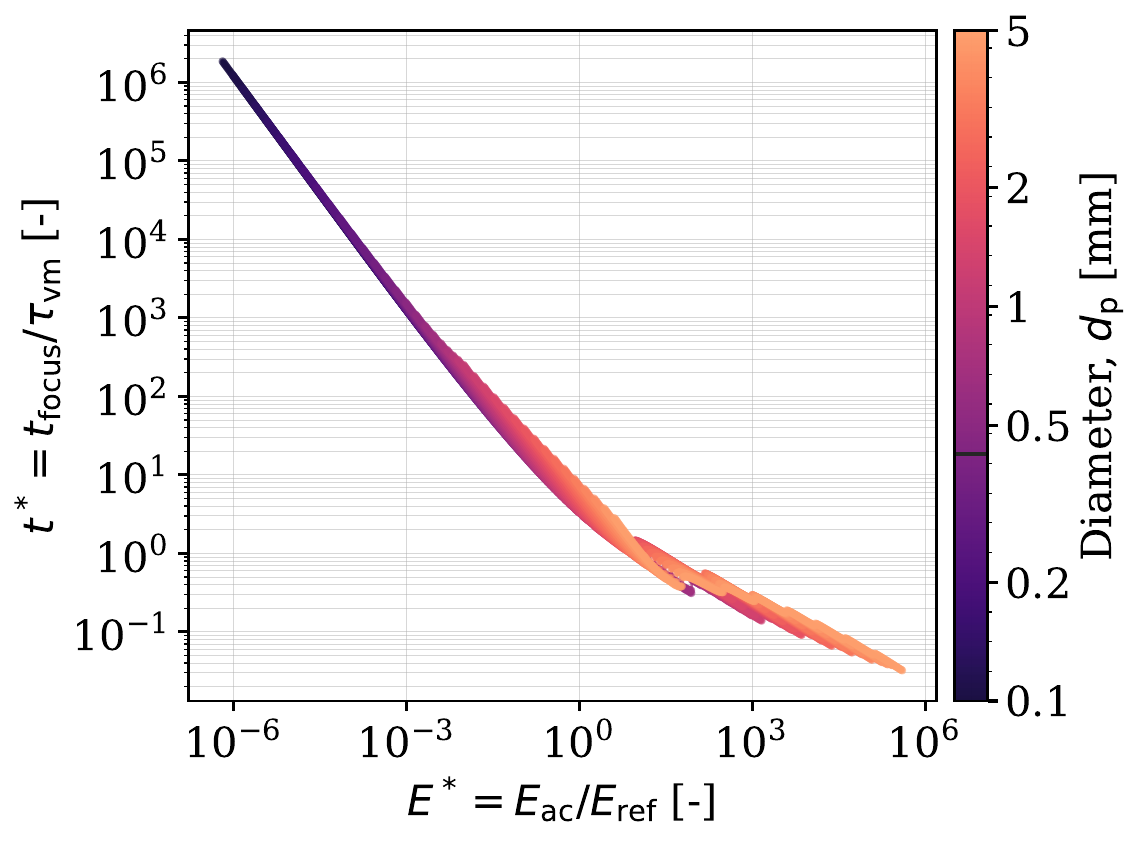}
      \caption{}
    \end{subfigure}
    \caption{Dimensionless focusing time $t^* = t_\mathrm{focus}/\tau_\mathrm{vm}$ against dimensionless acoustic energy density $E^* = E_\mathrm{ac}/E_\mathrm{ref}$~\eqref{eq:dimless} computed with the PPM with gravity (a)~along the acoustic axis, case~(ii), and (b)~along the flow, case~(iii). In (a) the curves start at $E_\mathrm{ac}^\mathrm{g}$~\eqref{eq:gravity_design_floor}. In (b) they start at the $E_\mathrm{ac}$ below which the Saffman lift~\eqref{eq:saffman}, absent from the PPM, exceeds the radiation force, and the black line on the colour bar is the diameter, $\SI{0.42}{\milli\meter}$, above which the streamwise slip velocity exceeds $U_\mathrm{b}$.}
    \label{fig:gravity}
\end{figure}

Gravity along the acoustic axis, case~(ii), sets a minimum acoustic energy density that does not depend on the particle diameter, because the radiation force and the net weight are both proportional to $V_\mathrm{p}$. The particle rests at the position $y_\mathrm{eq}$ where the radiation force~\eqref{eq:farf} balances the net weight~\eqref{eq:buoy}, and the energy of the criterion~\eqref{eq:focus_energy} is measured from this position. This position exists only if
\begin{equation}
    E_\mathrm{ac} \;\geq\; E_\mathrm{ac}^\mathrm{g} = \frac{(\rho_\mathrm{p}-\rho_\mathrm{f})\,g}{3 k \Phi},
    \label{eq:gravity_design_floor}
\end{equation}
which is $\SI{5.9}{\joule\per\cubic\meter}$ for polystyrene in water at $\SI{30}{\kilo\hertz}$. The PR-DNS at $1$ and $\SI{2.5}{\milli\meter}$ retain the particle \SI{5}{\percent} above $E_\mathrm{ac}^\mathrm{g}$ and lose it \SI{5}{\percent} below. This minimum exceeds $E_\mathrm{ac}^\mathrm{crit}$ for particles larger than $\SI{0.7}{\milli\meter}$ and sets the lowest acoustic energy density at which the particle can be focused. The acoustic stiffness at $y_\mathrm{eq}$, $k_\mathrm{a}\sqrt{1 - (E_\mathrm{ac}^\mathrm{g}/E_\mathrm{ac})^2}$, tends to zero close to this minimum, so the particle focuses more slowly than without gravity and each curve of figure~\ref{fig:gravity}(\textit{a}) rises near its start. Above $3\,E_\mathrm{ac}^\mathrm{g}$ the curves join those of figure~\ref{fig:settling_adim}(\textit{a}), so gravity along the acoustic axis matters only near its minimum.

Gravity along the flow, case~(iii), gives the particle a streamwise slip velocity, and this slip changes the focusing time only outside the Stokes regime. The Stokes drag is linear in $\vm{u}_\mathrm{r}$ and keeps the streamwise and transverse motions independent. The drag~\eqref{eq:drag} outside the Stokes regime depends on the norm of the slip velocity, so the streamwise slip increases the drag on the transverse motion. The added drag slows the migration and damps the residual oscillation faster than in case~(i) (figure~\ref{fig:gravity}(\textit{b})). Particles larger than $\SI{0.8}{\milli\meter}$ focus later than in case~(i) for $E^* < 2.5$, by up to a factor of $2.7$, and earlier for $2.5 < E^* < 300$, by up to a factor of $2.8$.

\subsection{Accuracy and range of applicability of the PPM}
\label{sec:leaves_out}\label{sec:val_diameter}

The comparison of \S\,\ref{sec:validation} is extended to nine diameters from $0.1$ to $\SI{5}{\milli\meter}$, with PR-DNS covering at least $0.4 \leq \zeta \leq 1.5$. A damping ratio is fitted to each trajectory of the PR-DNS and of the PPM by adjusting $\ddot{\theta} + 2\zeta\omega_\mathrm{n}\dot{\theta} + \omega_\mathrm{n}^2 \sin\theta = 0$, with $\theta = 2ky$, by least squares. Near critical damping, the PPM reproduces the damping ratio of the PR-DNS within \SI{5}{\percent} up to $\SI{1}{\milli\meter}$, and underestimates it for larger particles, by \SI{30}{\percent} at $\SI{2.5}{\milli\meter}$ and by \SI{46}{\percent} at $\SI{5}{\milli\meter}$ (table~\ref{tab:val_diameter}). The walls, absent from the PPM, increase the drag~\citep{happelLowReynoldsNumber1983}, and $d_\mathrm{p}/H$ grows with $d_\mathrm{p}$ in these simulations, so their contribution cannot be separated from the error of the other forces.

\begin{table}
  \centering
  \begin{tabular}{lccccccccc}
    $d_\mathrm{p}$ (\si{\milli\meter}) & $0.1$ & $0.2$ & $0.4$ & $0.8$ & $1$ & $1.6$ & $2.5$ & $3.5$ & $5$ \\
    $d_\mathrm{p}/H$ & $0.004$ & $0.008$ & $0.016$ & $0.032$ & $0.04$ & $0.064$ & $0.1$ & $0.14$ & $0.2$ \\[3pt]
    $\zeta_\mathrm{PPM}/\zeta_\mathrm{PR\text{-}DNS}$ & $0.99$ & $0.96$ & $1.01$ & $1.01$ & $1.00$ & $0.91$ & $0.70$ & $0.66$ & $0.54$ \\
  \end{tabular}
  \caption{Ratio of the damping ratio fitted to the PPM trajectory to the damping ratio fitted to the PR-DNS trajectory, for the simulation closest to $\zeta = 1$ at each particle diameter. At $3.5$ and $\SI{5}{\milli\meter}$ the PR-DNS does not oscillate at $\zeta = 1$, and the simulations at $\zeta = 0.84$ and $0.64$, where its fitted damping ratio is closest to $1$, are used.}
  \label{tab:val_diameter}
\end{table}

\begin{figure}
  \centering
  \includegraphics[width=0.6\linewidth]{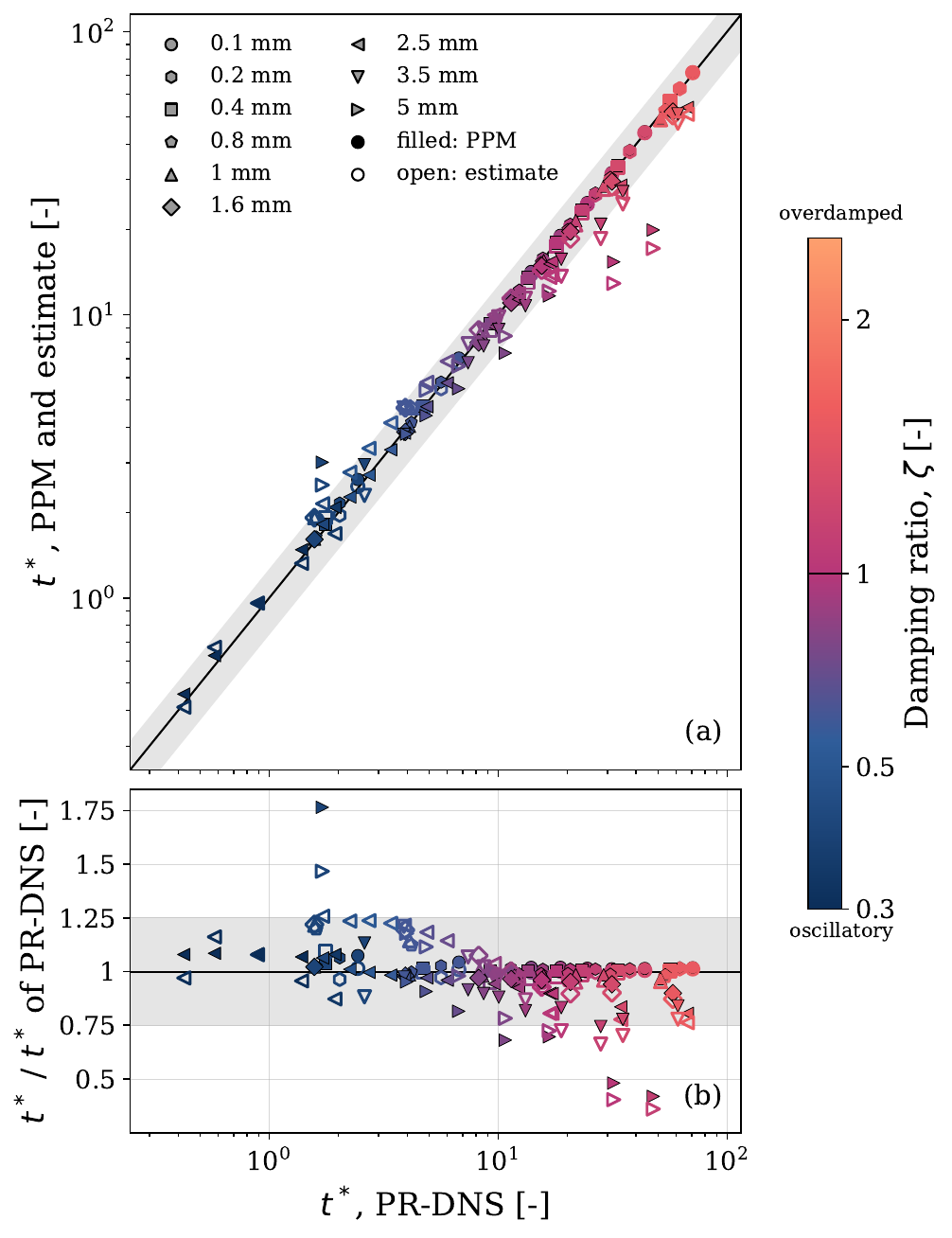}
  \caption{Dimensionless focusing time $t^* = t_\mathrm{focus}/\tau_\mathrm{vm}$ of the PPM (filled symbols) and of the estimate~\eqref{eq:tfocus_max} (open symbols) for the simulations in which the PR-DNS focuses. The PR-DNS at $\SI{5}{\milli\meter}$ with $\zeta = 1.25$ and $1.5$ do not focus within the simulated time and are not shown. The symbol gives the particle diameter and the colour gives $\zeta$. (a)~Against $t^*$ of the PR-DNS. The line is the equality and the shaded area a difference of \SI{25}{\percent}. (b)~Ratio to $t^*$ of the PR-DNS.}
  \label{fig:val_tfocus_parity}
\end{figure}

The error of the PPM is smaller on the focusing time than on the damping ratio (figure~\ref{fig:val_tfocus_parity}). Its focusing time is within \SI{25}{\percent} of that of the PR-DNS in \SI{93}{\percent} of the simulations, and those beyond \SI{25}{\percent} are all at $3.5$ and $\SI{5}{\milli\meter}$. At these diameters the PPM focuses earlier than the PR-DNS, since with less damping the particle approaches the node faster. The estimate~\eqref{eq:tfocus_max} is within \SI{25}{\percent} of the PR-DNS in \SI{90}{\percent} of the simulations, and those beyond \SI{25}{\percent} are all at $\SI{2.5}{\milli\meter}$ and above, where the PPM also underestimates the damping.

%% file: 6-conclusions.tex
The focusing of polystyrene particles of $\SI{100}{\micro\meter}$ to $\SI{5}{\milli\meter}$ at the pressure node of a standing acoustic wave was studied with PR-DNS, a PPM and a mass-spring-damper analogy of the PPM.

The focusing time has two regimes. In the migration regime the particle moves to the node, and with the Stokes drag the focusing time is inversely proportional to $E_\mathrm{ac}$. For $\zeta < 0.43$ the particle overshoots the node by more than the amplitude at which focusing is declared, and the focusing time is set by the decay of its oscillation. If the drag kept its Stokes value, this decay would not depend on $E_\mathrm{ac}$ and the focusing time would level off at $3\,\tau_\mathrm{vm}$. The drag on a millimetre-scale particle grows faster than linearly with its velocity, so a faster oscillation is damped faster. The focusing time therefore keeps decreasing, as $E_\mathrm{ac}^{-0.46}$ to $E_\mathrm{ac}^{-0.37}$ for particles of $1$ to $\SI{5}{\milli\meter}$. The PR-DNS reach $0.42\,\tau_\mathrm{vm}$ at $\SI{2.5}{\milli\meter}$. Doubling $E_\mathrm{ac}$ shortens the focusing time by \SI{23}{\percent} to \SI{28}{\percent} for $E^* \geq 10$, against \SI{50}{\percent} in the migration regime. Compared with the same model without it, the history force lengthens the focusing time by \SI{13}{\percent} for $1 < E^* < 100$ and shortens it by \SI{34}{\percent} above $E^* = 10^4$ in the median.

The analogy gives the acoustic energy density of critical damping in closed form~\eqref{eq:e_crit}. It varies as $d_\mathrm{p}^{-4}$, because every particle of a given material is critically damped at the same Womersley number, and $E_\mathrm{ac}^\mathrm{crit} d_\mathrm{p}^4 = \SI{1.7e-12}{\joule\meter}$ for polystyrene in water at $\SI{30}{\kilo\hertz}$. With the drag and the history force at the Reynolds number of the oscillation, the analogy also estimates the focusing time within \SI{25}{\percent} of the PPM in \SI{99}{\percent} of the simulations of the parametric study, without a fitted parameter.

Gravity along the acoustic axis sets a minimum acoustic energy density~\eqref{eq:gravity_design_floor} that does not depend on the diameter, and exceeds that of critical damping for particles larger than $\SI{0.7}{\milli\meter}$. Gravity along the flow changes the focusing time by up to a factor of $2.8$, and only outside the Stokes regime.

At $\SI{2.5}{\milli\meter}$ the PPM reproduces the focusing time of the PR-DNS within \SI{10}{\percent} for $E_\mathrm{ac} \geq \SI{0.06}{\joule\per\cubic\meter}$. Near critical damping, it reproduces the damping ratio within \SI{5}{\percent} up to $\SI{1}{\milli\meter}$ and underestimates it by \SI{30}{\percent} to \SI{46}{\percent} from $2.5$ to $\SI{5}{\milli\meter}$, where the walls, absent from the PPM, or a missing wake interaction force may contribute.

The model and the closed-form criterion give design relations for the acoustic focusing of millimetre-scale particles at finite Reynolds number. Future work includes extending the present work to a turbulent background flow as well as non-spherical particles and swarms of particles in the non-dilute regime.

%% file: annexes.tex
\section{Sensitivity to the threshold $\varepsilon_\mathrm{E}$}
\label{app:verification}\label{app:criterion}

Table~\ref{tab:criterion_depth} gives the median of the relative error $\lvert e_t \rvert$~\eqref{eq:discrepancy} of the focusing time of the PPM against the PR-DNS for three values of $\varepsilon_\mathrm{E}$, on the PR-DNS of \S\S\,\ref{sec:val_trajectories} and~\ref{sec:val_diameter}. For $d_\mathrm{p} \leq \SI{1.6}{\milli\meter}$ the median is \SI{2}{\percent} at the three thresholds. For larger particles it increases as $\varepsilon_\mathrm{E}$ decreases, because a lower threshold places the focusing time later in the residual oscillation, where the underestimated damping of the PPM (table~\ref{tab:val_diameter}) has a larger effect.

\begin{table}
  \centering
  \begin{tabular}{lccc}
    $\varepsilon_\mathrm{E}$ & $0.05$ & $0.02$ & $0.01$ \\[3pt]
    $d_\mathrm{p} = 0.1$ to $\SI{1.6}{\milli\meter}$ ($48$ simulations) & $2$ & $2$ & $2$ \\
    $d_\mathrm{p} = \SI{2.5}{\milli\meter}$ ($17$ simulations) & $7$ & $9$ & $10$ \\
    $d_\mathrm{p} = 3.5$ and $\SI{5}{\milli\meter}$ ($20$ simulations) & $17$ & $26$ & $30$ \\
  \end{tabular}
  \caption{Median of the relative error $\lvert e_t \rvert$ (\si{\percent}) of the focusing time of the PPM against the PR-DNS~\eqref{eq:discrepancy}, for three values of the threshold $\varepsilon_\mathrm{E}$ of~\eqref{eq:focus_energy}. At $3.5$ and $\SI{5}{\milli\meter}$ the PR-DNS focuses in $18$, $18$ and $15$ of the $20$ simulations.}
  \label{tab:criterion_depth}
\end{table}

\section{Mass-spring-damper analogy}
\label{app:msd}

\subsection{Closed-form estimate of the focusing time}
\label{app:msd_estimate}

The three times of the estimate~\eqref{eq:tfocus_max} are
\begin{equation}
  t_\text{migration} = \int_{s_\varepsilon}^{\lvert y_0 \rvert} \frac{\mathrm{d}s}{U_\text{qs}(s)},
  \qquad
  t_\text{overshoot} = \frac{\pi}{\omega_\mathrm{n}},
  \qquad
  \tau_\text{decay} = \int_{A_\varepsilon}^{A_1} \frac{2\,m(A)}{c_\text{eq}(A) + c_\text{hist}(A)} \frac{\mathrm{d}A}{A}.
  \label{eq:tau_decay}
\end{equation}
The migration time is the time to travel from $\lvert y_0 \rvert$ to the distance $s_\varepsilon = \arccos(1 - \varepsilon_\mathrm{E})/2k$ from the node, at which the criterion~\eqref{eq:focus_energy} is met. The travel is at the migration velocity $U_\text{qs}(s)$, for which the drag~\eqref{eq:drag} balances the radiation force~\eqref{eq:farf} at the distance $s$. The decay time is the time over which the amplitude $A$ of the residual oscillation decreases from the first overshoot $A_1$ to $A_\varepsilon$. $c_\text{eq}(A)$ is the damping coefficient that dissipates the same energy as the drag~\eqref{eq:drag} over one cycle of amplitude $A$~\citep{caugheyEquivalentLinearizationTechniques1963}. $c_\text{hist}(A)$ and $m(A) - m_\mathrm{p} - C_\text{VM}\, m_\mathrm{f}$ are the parts of the history force~\eqref{eq:basset_full} with the kernel~\eqref{eq:mei_kernel} in phase with the velocity and with the acceleration, for a sinusoidal motion of amplitude $A$ and angular frequency $\omega_\mathrm{n}$. The parameter $r_i$ is taken at the Reynolds number $\rho_\mathrm{f} d_\mathrm{p} \omega_\mathrm{n} A/\mu$. They reduce to $c_\text{Basset}$ and $m_\text{Basset}$ as this Reynolds number tends to zero. The overshoot is $A_1 = \lvert y_0 \rvert \exp(-\pi\sigma/\omega_\mathrm{n})$, with the decay rate $\sigma = (c_\text{eq} + c_\text{hist})/2m$ at the amplitude $(\lvert y_0 \rvert A_1)^{1/2}$.

\subsection{Decay regime}
\label{app:msd_decay}

From~\eqref{eq:zeta}, the decay rate of the residual oscillation is $\zeta\,\omega_\mathrm{n} = c_\text{eff}/2m_\text{eff}^\text{total}$. With the Stokes drag and without the history force it does not depend on $E_\mathrm{ac}$, and the decay time is
\begin{equation}
  \tau_\text{decay}^\text{Stokes} = \frac{2\,(m_\mathrm{p} + C_\text{VM}\, m_\mathrm{f})}{3\pi\mu d_\mathrm{p}} = 2\,\tau_\mathrm{vm}.
  \label{eq:tau_min}
\end{equation}
The energy ratio of~\eqref{eq:focus_energy} then decreases as $\exp(-2t/\tau_\text{decay}^\text{Stokes})$, so that $t^* = \ln(1/\varepsilon_\mathrm{E})$. With $C_\mathrm{D} \propto \Reynolds_\mathrm{p}^{n_\mathrm{D}}$, the damping coefficient of the drag is proportional to the velocity of the oscillation to the power $1+n_\mathrm{D}$, and the decay time scales as $E_\mathrm{ac}^{-(1+n_\mathrm{D})/2}$. The exponent is $0$ in the Stokes regime, $-1/4$ for $n_\mathrm{D} = -1/2$, which the drag correlation~\eqref{eq:drag} reaches at $\Reynolds_\mathrm{p} \approx 65$, and $-1/2$ for a drag coefficient independent of $\Reynolds_\mathrm{p}$.

The contributions of the drag and of the history force in \S\,\ref{sec:results_tstar} are separated by repeating the computations of figure~\ref{fig:settling_adim} with \PPMh{}.

Table~\ref{tab:history_share} gives the share of the dissipation due to the history force in the PPM. At a given $E^*$ this share depends on $\textit{KC}$ and not on the particle diameter: for particles from $0.25$ to $\SI{1}{\milli\meter}$ released at $1.25$ diameters from the node ($\textit{KC} = 7.9$), it is $0.34$ at $E^* = 10^3$ (with $E_\mathrm{ref}$ for $\lvert y_0 \rvert = \lambda/8$) for all diameters, and $0.17$ for a release at $5$ diameters. With the release at $\lvert y_0 \rvert = \lambda/8$, $\textit{KC}$ decreases as the diameter increases, and this explains the dependence on the diameter seen in table~\ref{tab:history_share}. This is consistent with the forces on a body in an oscillating flow, where the unsteady contribution increases as $\textit{KC}$ decreases~\citep{keuleganForcesCylindersPlates1958}.

\begin{table}
  \centering
  \begin{tabular}{lcccccc}
    $d_\mathrm{p}$ (\si{\milli\meter}) & $0.1$ & $0.25$ & $0.5$ & $1$ & $2.5$ & $5$ \\
    $\textit{KC}$ & $390$ & $160$ & $79$ & $39$ & $16$ & $7.9$ \\[3pt]
    $E^* = 10^2$ & $0.03$ & $0.06$ & $0.08$ & $0.11$ & $0.19$ & $0.27$ \\
    $E^* = 10^3$ & $0.03$ & $0.06$ & $0.08$ & $0.15$ & $0.25$ & $0.35$ \\
    $E^* = 10^4$ & $0.02$ & $0.04$ & $0.06$ & $0.13$ & $0.25$ & $0.36$ \\
  \end{tabular}
  \caption{Share of the dissipation due to the history force in the PPM, defined as the work of the history force along $y$ from the release to the focusing time divided by the sum of the works of the history force and of the drag, for a release at $y_0 = -\lambda/8$. $\textit{KC} = 2\pi\lvert y_0 \rvert/d_\mathrm{p}$ is the Keulegan--Carpenter number. The entries below $\SI{1}{\milli\meter}$, and those at $\SI{1}{\milli\meter}$ for $E^* \geq 10^3$, lie above $E_\mathrm{ac} = \SI{e4}{\joule\per\cubic\meter}$, outside the parametric study.}
  \label{tab:history_share}
\end{table}

\subsection{Limits of the analogy}
\label{app:msd_limits}

The analogy is not used to compute trajectories. The damping ratio is evaluated with the Stokes drag, the linearised radiation force exceeds~\eqref{eq:farf} by a factor of $\pi/2$ at $y_0$, and the coefficients $c_\text{Basset}$ and $m_\text{Basset}$ assume a sinusoidal motion whereas the motion is a decaying transient. The history force also makes the characteristic equation of~\eqref{eq:msd} of fractional order, so the change from a monotonic to an oscillatory approach is gradual around $\zeta = 1$.